\documentclass{article}
\usepackage{cite}
\usepackage[dvipsnames]{xcolor}
\newcommand{\p}[1]{(\ref{#1})}

\newcommand{\cF}{{\cal F}}

\newcommand{\cD}{{\cal D}}

\newcommand{\cW}{{\cal W}{}}

\newcommand{\cbD}{\overline{\cal D}{}}
\newcommand{\cbW}{\overline{\cal W}{}}

\newcommand{\bX}{{\overline X}{}}

\newcommand{\bD}{{\overline D}{}}

\newcommand{\bA}{{\overline A}{}}

\newcommand{\bK}{{\overline K}{}}
\newcommand{\bL}{{\overline L}{}}

\newcommand{\bSigma}{{\overline \Sigma}{}}
\newcommand{\bOmega}{{\overline \Omega}{}}
\newcommand{\bPsi}{{\overline \Psi}{}}
\newcommand{\bXi}{{\overline \Xi}{}}
\newcommand{\blambda}{{\bar\lambda}{}}
\newcommand{\bxi}{{\bar\xi}{}}
\newcommand{\bchi}{{\bar\chi}{}}

\newcommand{\bpsi}{{\bar\psi}{}}
\newcommand{\dalpha}{{\dot\alpha}{}}
\newcommand{\dbeta}{{\dot\beta}{}}

\newcommand{\be}{\begin{equation}}
\newcommand{\ee}{\end{equation}}
\newcommand{\bea}{\begin{eqnarray}}
\newcommand{\eea}{\end{eqnarray}}

\def\im{{\rm i}}

\newcommand{\nn}{\nonumber}

\usepackage{amscd,amsmath,amssymb}

\begin{document}
\thispagestyle{empty}
\vspace{2cm}
\begin{flushright}
\end{flushright}\vspace{2cm}
\begin{center}
{\Large\bf On interacting $4d,\, {\cal N}=1$ superfield model of
tensor hierarchy}
\end{center}
\vspace{1cm}

\begin{center}
{\large\bf
I.~Buchbinder${}^{a,b}$\footnote{buchbinder@theor.jinr.ru},
N.~Kozyrev${}^a$}\footnote{nkozyrev@theor.jinr.ru}
\end{center}

\begin{center}
${}^a$ {\it Bogoliubov  Laboratory of Theoretical Physics, JINR,
141980 Dubna, Russia}

${}^b$ {\it Center of Theoretical Physics, Tomsk State Pedagogical
University, 634061, Tomsk, Russia} \vspace{0.2cm}

\end{center}
\vspace{2cm}

\begin{abstract}\noindent
We consider the $4d$,\, ${\cal N}=1$ supersymmetric tensor
hierarchy, the bosonic content of which extends that of the model obtained by Scherk
and Schwarz by dimensional reduction of a $3$-form on a group
manifold. The theory is presented in superspace terms using interacting superfields corresponding to chiral, vector and linear
(tensor) multiplets. It is shown that these superfields can be consistently coupled to the Yang-Mills supermultiplet by introducing the latter in terms of complex prepotentials, realizing
the full symmetry of the ${\cal N}=1$, $d=4$ Yang-Mills theory. The
superfield transformations are reducible and form a closed algebra.
A superfield action is constructed, its component structure, the consistency of the equations of motion,  and its relation to the
corresponding bosonic theory are discussed.

\end{abstract}

\setcounter{page}{1}
\setcounter{equation}{0}


\section{Introduction}
Theories containing the antisymmetric fields of higher rank, or
$p$-forms, are a widely studied subject in theoretical and
mathematical physics, both in the string/brane context (see,
e.g.,\cite{GSchW,P,J,O,BBSch,FVP,BLT,Ta}), and as specific gauge
field theories. The earliest known models involved antisymmetric
$2$-tensors, massive \cite{KUMM} or massless \cite{OP}, and the free
theories of such fields were shown to be dual to the free massive vector
and massless scalar models, respectively. In the string theory
context the $2$-form field was introduced in \cite{KR}, but later
the supergravity theories in $10$ and $11$  dimensions were discovered, which
naturally incorporated not only $2$- but also $3$- \cite{11sugra}
and $4$-forms \cite{IIBsugra1,IIBsugra2}. The studies of dimensional
reductions of these supergravities led to complicated models
involving, in particular, interacting $p$-forms.

From the quantum field theory point of view, the $p$-form models are
of interest for several reasons. First, they possess an unusual gauge
structure, as even in the massless $2$-form case the gauge
transformation $\delta B_{MN} =\partial_M \Lambda_N - \partial_N
\Lambda_M$ vanishes for a non-trivial gauge parameter, in this case
$\Lambda_M = \partial_M \omega$. Such transformations are called
reducible. The theories with such gauge symmetries cannot be
quantized with the help of the standard Faddeev-Popov procedure
\cite{FP} and require special treatment \cite{BV}, as the corresponding Faddeev-Popov-DeWitt determinant
vanishes (see also the recent works \cite{KUZ1,KUZ2,BBKN1,BBKN2,ABBKN} and references
therein). It can be noted that $\Lambda_M$ and $\Lambda^\prime_M =
\Lambda_M +
\partial_M \omega$ lead to the same transformation of $B_{MN}$, and
the gauge parameter is effectively defined up to its own gauge
transformation. The latter can be reducible on its own, and the
transformations of massless $p$-forms are of $p-1$ degree of
reducibility, further complicating quantization.

The second aspect of $p$-form models is the notorious difficulty of
introducing interactions. Though minimal interaction with gravity
can be established in a straightforward way, typical interactions
between the forms that are compatible with the usual gauge symmetry
are limited and cannot be deformed in a non-Abelian way
\cite{henneaux1,bekaert1}. From this point of view, models that were
produced by dimensional reduction or were inspired by it are
especially interesting, as compactification on spaces other than
tori, if consistent, produces interactions with non-Abelian gauge
fields. Consistent compactifications are known for $d=11$
supergravity on $AdS_4\times S^7$ \cite{dWN} and $AdS_7 \times S^4$ \cite{PvNT}, as well as
$d=10$ supergravity on $AdS_5\times S^5$ \cite{KRvN}, but from the model-building
point of view, the most convenient are reductions on group
manifolds, which are always consistent \cite{dewitt}, and tensor
hierarchies
\cite{tenshier1,tenshier11,tenshier2,tenshier3,tenshier4}, which were
developed to study general supergravity compactifications but
are not limited to this application. One of the simplest, yet already
complex, models of this kind is the model obtained by Scherk and
Schwarz \cite{scherk} in the study of supergravity reductions.
Assumed to live in four dimensions, it involves the complete set of
forms that have field strengths in $d=4$, and scalar, vector and
$2$-tensor fields are non-Abelian. Dynamical consistency of this
model (absence of contradictions among the equations of motion) was
shown in \cite{nishino2}, which makes this model a good starting
point for studying all the tensor hierarchies in $d=4$.\footnote{Most
general tensor hierarchy in $d=4$ was introduced in
\cite{bergshoeff1}. }

For models developed in the string theory context, it is natural to
construct supersymmetric extensions. The superfield Abelian tensor
hierarchies have been known since $1980$, when $d=4$ superfields extending
real scalars, vectors, and $2$- and $3$-forms were found
\cite{gates}. The non-Abelian model involving these forms was
introduced in \cite{becker1,becker2,becker3} to find a formulation of
$d=11$ supergravity in terms of ${\cal N}=1$, $d=4$ superfields.
Simpler models of ${\cal N}=1$, $d=4$ supersymmetric hierarchy were
constructed in \cite{nishino}, which involved only the non-Abelian
$2$-form, Yang-Mills and St\"uckelberg vector fields, as well as
their superpartners. A common feature of these theories is the way in which the Yang-Mills field is introduced through the superfield
connection, which differs from the usual one, involving a real gauge
Lie algebra valued superfield $V$, and raises the question of whether
it is possible to construct the system in a more conventional way. In
this paper, we reexamine this system to show that a consistent
description of non-Abelian tensor hierarchies in $d=4$ has to employ
the formulation of the Yang-Mills theory with its maximal symmetry
group, the transformations of which are parameterized by both chiral and
real general superfields, made explicit. Then the properly closing
gauge algebra, in contrast to the assumptions made in
\cite{becker1,becker2}, has to involve either transformations of
both types or only chiral ones, if the real transformations have been
gauge-fixed, but cannot be reduced to real transformations only.

The purpose of this work is to establish the correct algebra of
superfield transformations that extends the known tensor hierarchy
to the superfield level and to determine whether the reducibility
properties of the bosonic model extend to the superfield case. We also study the simplest superfield gauge-invariant action that contains all the bosonic fields of the hierarchy and show
that it produces rather complicated interactions.

Antisymmetrized expressions in this paper are assumed to include a
normalization coefficient that is equal to one divided by the number
of terms required for antisymmetrization. For example,
the antisymmetrized product of a vector $V_{\mu_1}$ and a totally
antisymmetric tensor with $p$ indices $A_{\mu_2 \mu_3 \ldots
\mu_{p+1}}$ is
\be\label{antisym1} V_{[\mu_1}A_{\mu_2 \mu_3 \ldots
\mu_{p+1}]} = \frac{1}{p+1} \big( V_{\mu_1} A_{\mu_2 \mu_3 \ldots
\mu_{p+1}} -  V_{\mu_2} A_{\mu_1 \mu_3 \ldots \mu_{p+1}} - V_{\mu_3}
A_{\mu_2 \mu_1 \ldots \mu_{p+1}} -\ldots - V_{\mu_{p+1}} A_{\mu_2
\ldots \mu_{p} \mu_{1}}\big).
\ee
The antisymmetrized product of
antisymmetric $2$-tensor $F_{\mu_1 \mu_2}$ and totally antisymmetric
$p$-tensor requires not $(p+2)(p+1)$ but $(p+1)(p+2)/2$ terms, and
\bea\label{antisym2} F_{[\mu_1 \mu_2 }A_{\mu_3 \mu_4 \ldots
\mu_{p+2}]} &=& \frac{2}{(p+1)(p+2)} \big( F_{\mu_1\mu_2} A_{\mu_3
\mu_4 \ldots \mu_{p+2}} -  F_{\mu_1 \mu_3 } A_{\mu_2 \mu_4 \ldots
\mu_{p+2}} -\nn
\\ &&- F_{\mu_3 \mu_2 } A_{\mu_1 \mu_4 \ldots \mu_{p+2}}-\ldots +
F_{\mu_{p+1}\mu_{p+2}} A_{\mu_3 \mu_4 \ldots \mu_{1} \mu_{2}}\big).
\eea
The symbol $|$ between the indices is used to separate indices not
subject to antisymmetrization. In other contexts, it is used to denote the
formal limit $\theta^\alpha \rightarrow 0$, $\bar\theta^\dalpha
\rightarrow 0$. Conventions on the properties of the $d=4$
$\sigma$-matrices follow \cite{IMSS}.

\section{The non-Abelian tensor model}
In this section we briefly consider the basic aspects of the
interacting tensor hierarchy, the supersymmetric version of which we plan to construct.

The field models containing non-Abelian antisymmetric tensor
fields can in principle be obtained by dimensional reduction of
gravitationally coupled $p$-form theories. One of the simplest yet
interesting examples is a system first considered  in \cite{scherk},
where a reduction of a $3$-form was performed with a group manifold
playing the role of the compact space. Without going into the details of the
reduction procedure, extensively described e.g. in \cite{BK1}, one
can say that the resulting system contains a Yang-Mills field,
a $3$-form, a $2$-form, vector fields and scalar fields, transforming as the
products of adjoint representations of the Yang-Mills gauge group,
\bea\label{Btrans}
\delta B_{MNP} &=& 3\partial_{[M }\Lambda_{NP]} - 3\kappa^{-1} \cF_{[MN a}{\Lambda}_{P]a}, \nn \\
\delta B_{MNa} &=& 2\nabla_{[M} {\Lambda}_{N]a}-\kappa^{-1}\cF_{MNb}{\Lambda}_{ab} + f_{amn}k_m B_{MNn}, \nn \\
\delta B_{Mab} &=& \nabla_M {\Lambda}_{ab} +\kappa f_{abc}{\Lambda}_{Mc} + 2f_{[a|mn}k_m B_{Mn|b]}, \\
\delta B_{abc} &=& 3 f_{[a|mn}k_m B_{n|bc]} - 3\kappa
f_{[ab|d}{\Lambda}_{d|c]},\nn \eea
forming a tensor hierarchy in
$d=4$ spacetime, which contains tensors of ranks 3,2,1, and 0. The field strengths, homogeneously transforming with respect
to \p{Btrans},
\bea\label{HB}
H_{MNPQ} &=& 4\partial_{[M}B_{NPQ]} + 6 \kappa^{-1} \cF_{[MNa}B_{PQ]a} , \nn \\
H_{MNPa} &=& 3 \nabla_{[M} B_{NP]a} +3 \kappa^{-1}\cF_{[MN b}B_{P] ab} , \nn \\
H_{MNab} &=& 2\nabla_{[M} B_{N]ab} + \kappa^{-1} \cF_{MN c}B_{abc} - \kappa f_{abc}B_{MN c},  \\
H_{Mabc} &=& \nabla_M B_{abc} +3\kappa f_{[ab|d} B_{M d|c]} , \nn \\
H_{abcd} &=& -6\kappa f_{[ab|m}B_{m|cd]}, \nn \eea also follow from
the dimensional reduction procedure. The simple invariant action
involving squares of the field strengths \p{HB} is
\be\label{bosact}
S=-\int d^4 x \Big\{ \alpha_3 H_{ABCD}H^{ABCD}+ \alpha_2 H_{ABC
a}H^{ABC}_a +\alpha_1 H_{ABab}H^{AB}_{ab}+ \alpha_0
H_{Aabc}H^{A}_{abc} + \alpha_{mass} H_{abcd}^2   \Big\},
\ee
where
the Lagrangian is exactly invariant under \p{Btrans}. Here
$\alpha_i$ are non-negative real numbers \footnote{The dimensional
reduction leads to $\alpha_2=4\alpha_3$, $\alpha_1 =6\alpha_3$,
$\alpha_0=4\alpha_3$, $\alpha_{mass} =\alpha_3$, but it is not
necessary to limit the consideration to these values.} and
$\alpha_2$, $\alpha_1$, $\alpha_0$ have to be non-zero, as otherwise tensor, vector or scalar fields would not have a kinetic term
while still being present in the action and \p{bosact} would fail to
produce acceptable equations of motion. For these $\alpha_i$ this system is
consistent \cite{nishino2}; the action of derivatives on its equations of motion does not produce
equations of lower degree. An important feature of the transformations
\p{Btrans} is that they are reducible, just as the Abelian ones
\cite{BK1}, and the parameters $\Lambda_{AB}$, $\Lambda_{Aa}$,
$\Lambda_{ab}$ are defined up to their own gauge parameters.

The purpose of this article is to construct and study the
supersymmetric version of this system. To achieve this, it is
necessary to determine the superfields that may contain component
fields $B_{MNP}$, $B_{MNa}$, $B_{Mab}$, $B_{abc}$ and the Yang-Mills
field $A_{Ma}$. Then one should find the gauge transformations of
these superfields that generalize \p{Btrans}, study their
reducibility, determine the invariant field strengths and the
possible action, which should possess the bosonic limit generalizing
\p{bosact} and produce non-contradictory equations of motion.

\section{The non-Abelian superfield tensor hierarchy}
The theory that can be considered a supersymmetric generalization of
the model discussed in \cite{scherk,nishino2,BK1} has to involve
various tensor, vector and scalar fields that should be the
components of multiplets of ${\cal N}=1$ supersymmetry. The best
known multiplet that contains a $2$-form is the linear multiplet,
also known as the tensor multiplet, which contains also a scalar and a
Majorana fermion. The $3$-form can be considered a component
of a modified chiral multiplet, which contains two complex scalars,
a Majorana fermion and one auxiliary field, with the second auxiliary field being replaced by the
field strength of the $3$-form \cite{binetruy1,ovrut1,BK1988}. Though these
fields can also be put into other multiplets (for example, the multiplet involving two antisymmetric tensors
\cite{townsend1} and the complex $3$-form multiplet in \cite{KTM}), the two above seem to
be most convenient for the purpose of supersymmetric generalization,
as they allow us to reproduce exactly the tensor content of the
system \cite{scherk}, though at the cost of adding more scalar
fields.

Even though the original bosonic system was obtained by dimensional
reduction, this should not be expected for a general supersymmetric
one, as the dimension of the original spacetime (which is the sum of
dimensions of the final spacetime and the gauge group) in this case
can be at most $11$. To construct a supersymmetric generalization, we,
instead, consider the gauge transformations of the fields of the
bosonic model and deform the Abelian gauge transformation laws of
appropriate superfields in a similar way. Then the invariants of these
modified transformations can be used to construct the supersymmetric
action.

\subsection{Superfields of the Abelian tensor hierarchy}
Let us briefly describe the Abelian supermultiplets that contain the
tensor and vector components in terms of superfield prepotentials.

The Abelian tensor multiplet is described by chiral fermionic
superfields $\chi_{\alpha}$, $\bar\chi_{\dot\alpha} = \big(
\chi_{\alpha} \big)^\dagger$ with gauge transformations
\bea\label{linmult}
\bD_{\dot\alpha} \chi_\alpha =0, \;\; D_\alpha
{\bar\chi}_{\dot\alpha} =0,\;\; \delta \chi_\alpha = \im \bD{}^2
D_\alpha \Lambda, \;\; \delta {\bar\chi}_{\dot\alpha} = -\im D{}^2
\bD_{\dot\alpha} \Lambda.
\eea
These transformations leave invariant
the real superfield $L = D{}^\alpha \chi_\alpha +
\bD_{\dot\alpha}{\bar\chi}{}^{\dot\alpha}$, which is the field
strength of the multiplet. The $\chi_{\alpha}|$,
$\bar\chi_{\dot\alpha}|$, $D{}^\alpha \chi_\alpha -
\bD_{\dot\alpha}{\bar\chi}{}^{\dot\alpha}|$ components can be put to
zero by partial gauge fixing of $\Lambda$-transformations, and the
remaining independent components are the scalar $L|$, antisymmetric
tensor $D_{(\alpha}\chi_{\beta)}|$,
$\bD_{(\dot\alpha}{\bar\chi}_{\dot\beta)}|$ and fermions $D_{\alpha}
L |$, $\bD_{\dot\alpha}L|$.

The Abelian vector multiplet is known to be described by a real
superfield potential $S$ with the gauge transformation law
\be\label{vectmult}
\delta S = \Sigma + {\overline \Sigma}, \;\;
\bD_\dalpha \Sigma =0, \;\; D_\alpha \bSigma =0. \;\;
\ee
As a
result, the first components of this superfield, such as $S|$, $D_\alpha
S|$, $\bD_{\dalpha} S|$, $D^2 S|$, $\bD^2 S|$, represent the pure
gauge degrees of freedom and are zero in the Wess-Zumino gauge. The
component $[D_\alpha, \bD_\dalpha]S$ is the electromagnetic
potential and shifts by $\partial_{\alpha\dalpha}(2\im \Sigma
-2\im \bSigma)|$, while the fermionic components $\bD^2 D_\alpha S|$
and $D^2 \bD_\alpha S|$ and the auxiliary bosonic component $D^\alpha
\bD^2 D_\alpha S| = \bD_\dalpha D^2 \bD^\dalpha S|$ are gauge
invariant.

The description of the Abelian system involving an antisymmetric
$3$-tensor is less known. In \cite{gates,binetruy1,ovrut1,groh1,BK1988} it
was suggested that the appropriate superfield potential is a real
unconstrained superfield, just as for the vector multiplet, but with
gauge transformation law
\be\label{3tensmult}
\delta U = D{}^\alpha
\xi_\alpha + \bD_{\dalpha}\bxi{}^\dalpha, \;\; \bD_\dalpha
\xi_\alpha=0, \;\; D_\alpha \bxi_{\dalpha}=0.
\ee
Therefore, the
first components of $U$, $U|$, $D_\alpha U|$, $\bD_\dalpha U|$, can
be gauged away, while the vector component under \p{3tensmult}
transforms as expected for a $3$-form $\delta [D_\alpha,
\bD_\dalpha] U |= -4\im \partial^{\beta}_{\dalpha}
D_{(\alpha}\xi_{\beta)}|  -4\im
\partial_{\alpha}^{\dbeta} \bD_{(\dalpha}\bxi_{\dbeta)}|$, shifting
by a $2$-form strength. The scalars $D^2 U|$, $\bD^2 U|$, as well as
their derivatives $D_\alpha \bD^2 U|$, $\bD_\dalpha D^2 U|$ are
gauge invariant, while the last independent component is $\big( D^2
\bD^2 + \bD^2 D^2 \big)U|$. This component content is mostly similar
to that of the chiral multiplet, with one of the auxiliary fields replaced
by the strength of the $3$-form.

The remaining multiplet that can be used to add the scalar fields to
the system is the chiral multiplet, the only multiplet of $N=1$,
$d=4$ supersymmetry whose physical bosons are only scalars.

\subsection{Yang-Mills superfields}
To construct the supersymmetric generalization of the system in
\cite{scherk}, one should first couple the corresponding multiplets
to the Yang-Mills supermultiplet. Looking at the structure of
bosonic field strengths, one can assume that the minimal coupling
to the Yang-Mills field is sufficient to ensure the invariance with
respect to Yang-Mills transformations, while the couplings between
the forms ensure the invariance of the field strengths with respect
to shift transformations. However, this is not straightforward to
achieve. The usual approach to the ${\cal N}=1$ supersymmetric Yang-Mills
theory treats the non-Abelian vector as a component of the Lie
algebra-valued superpotential $V$, with $V$ transforming as
\be\label{YM1} \big(e^{2V} \big)^\prime_{ab} = \big(e^{\im
\blambda}\big)_{ac}\big( e^{2V}\big)_{cd}\big( e^{-\im
\lambda}\big)_{db}, \;\; \mbox{where} \;\;  D_{\alpha}\blambda_{ab} =
\bD_{\dalpha}\lambda_{ab} =0. \ee and $\lambda_{ab}$, $\blambda_{ab}$ are also Lie
algebra-valued. This superfield makes the kinetic term of the
standard chiral multiplet $\Phi$, $\overline{\Phi}$,
$\bD_{\dalpha}\Phi =0$, $D_\alpha \overline{\Phi}=0$ invariant with
respect to chiral gauge transformations \be\label{YMch}
S[\Phi,\overline{\Phi}, V] = \int d^4 x d^4 \theta
\overline{\Phi}e^{-2V}\Phi, \;\; \Phi^\prime = \Phi e^{-\im\lambda},
\;\; \overline{\Phi}^\prime = e^{\im \blambda}\overline{\Phi}. \ee
In the adjoint representation, one can write \be\label{YM2} V_{ab} =
\im f_{abc}V_c, \;\; \lambda_{ab} = \im f_{abc}\lambda_c, \;\;
\blambda_{ab} = \im f_{abc} \blambda_c, \;\; D_{\alpha}\blambda_a =
\bD_{\dalpha}\lambda_a =0, \ee where $\im f_{abc} =\big(
T_{a}\big)_{bc}$ are the Hermitian generators of the gauge group.

This approach is, however, not applicable to our system. If one
considers the tensor multiplet in the adjoint representation, its
fermionic superpotentials would have to (infinitesimally) transform
as
\be\label{deltachinaive}
\delta \chi_{\alpha a} =
f_{abc}\lambda_b \chi_{\alpha c}, \;\; \delta \bchi_{\dalpha a} =
f_{abc}\blambda_b \bchi_{\dalpha c}.
\ee
However, the tensor
multiplet field strength would have to transform as
\be\label{deltaLnaive} \delta L_a =  f_{abc} \lambda_b D^\alpha
\chi_{\alpha c} + f_{abc} \blambda_b \bD_\dalpha \bchi_c^{\dalpha} +
f_{abc} D^\alpha\lambda_b\,  \chi_{\alpha c} + f_{abc} \bD_\dalpha
\blambda_b\,  \bchi_c^{\dalpha}.
\ee
Replacing derivatives with
covariant ones can remove the terms with derivatives of $\lambda$,
$\blambda$, but this does not solve the problem, as this
transformation law is not even homogeneous for constant but complex
$\lambda$. Modifying $L_a$ by adding terms such as $\im f_{abc}V_b
( \cD^\alpha \chi_{\alpha c} - \cbD_\dalpha \bchi_c^{\dalpha})$ so that the new field strength can transform homogeneously $\delta {\tilde
L}_a =f_{abc} \frac{1}{2}(\lambda_b + \blambda_b){\tilde L}_c $
fails at second order in the expansion in $V$.

These results imply that the standard superfield
description of the Yang-Mills multiplet, which employs one real
superfield, is not very convenient for constructing the ${\cal N}=1$ tensor hierarchy. However, in \cite{wess1}, it
was pointed out that the general solution to the constraints on
Yang-Mills superconnections involves two superfields, and their
general transformations contain both chiral and general parameters
\footnote{This observation is also noted in \cite{GS1}.}. In the
works \cite{ivanovSYM,ivanovSYM2}, the most comprehensive superfield
description of the Yang-Mills theory with ${\cal N}=1$ supersymmetry was investigated from both geometric and
group-theoretic perspectives; it was shown that the full symmetry
group $G^c$ of this theory should be the complexification of the
gauge group $G$ of the original bosonic theory. Such a group can then be gauged by replacing its complex parameters with
appropriate complex superfields so that the standard Yang-Mills
potential parameterizes the coset space $G^c/G$. This approach
proves to be the most suitable for our purposes. As we will see, it
is convenient to describe the Yang-Mills multiplet by complex
potentials with transformation laws \cite{IMSS}
\be\label{Omegatr}
e^{\im \Omega^\prime} = e^{\im \lambda}e^{\im \Omega} e^{-\im k},
\;\; e^{\im \bOmega^\prime} = e^{\im \blambda}e^{\im \bOmega}
e^{-\im k},
\ee
Here, $k$ is a real superfield parameter taking values in
the same Lie algebra. As a result, the product $e^{\im
\bOmega}e^{-\im \Omega}$ transforms as
\be\label{Omegatr2}
\big(e^{\im \bOmega}e^{-\im \Omega}\big)^\prime = e^{\im
\blambda}e^{\im \bOmega} e^{-\im \Omega}e^{-\im \lambda}
\ee
and can be identified with $e^{-2V}$. The products of $\Omega$ and $\bOmega$
with chiral and antichiral superfields transform with the parameter
$k$
\bea\label{Omegach}
{\widetilde \Phi} = \Phi e^{\im \Omega }
\;\; \Rightarrow \;\;  {\widetilde \Phi}^\prime =
{\widetilde \Phi}e^{-\im k}, \;\; \nn \\
{\widetilde {\overline{\Phi}}} = e^{\im \bOmega } {\overline{\Phi}}
\;\; \Rightarrow \;\;  {\widetilde {\overline{\Phi}}}^\prime =
e^{\im k}{\widetilde {\overline{\Phi}}}.
\eea
For real representations, such as the adjoint one and its products, the
Hermitian group generators are antisymmetric and these
transformation laws are essentially the same. Therefore, the
non-Abelian chiral multiplet should be described by covariantly
chiral fermionic superfields in the adjoint representation, so that the
transformations of its field strength can be homogeneous. Then, it
is completely natural to assume that other unconstrained superfield
prepotentials that define $3$-form and vector multiplets also
transform via the $k$ supergroup.

It should be noted that one can fix the $k$ gauge symmetry by the
condition $\mbox{Re}\Omega =0$, or $\im \Omega=V$. Therefore,
complex potentials $\Omega$, $\bOmega$ describe the same degrees of
freedom as $V$. The $k$ transformations that preserve this gauge are
given by \be\label{Omegagauge} k = \frac{1}{2}(\lambda+\blambda) +\;
\mbox{series in} \;\; V, \ee which explains why the naive construction
\p{deltaLnaive} fails and the Noether procedure cannot be easily
implemented.

For fields that transform nontrivially  under the $k$
supergroup, one needs to define special covariant derivatives
$\cD_\alpha$, $\cbD_\dalpha$ \cite{IMSS,ivanovSYM,ivanovSYM2}. For a field
$Y_{[a_1 \ldots a_n]}$ in the antisymmetrized product of adjoint
representations they read
\bea\label{cDcbD}
&&\cD_\alpha Y_{a_1 \ldots a_n} = D_\alpha Y_{a_1 \ldots a_n} +n f_{[a_1 |bc}A_{\alpha b}Y_{c| a_2 \ldots a_n]}, \;\; \cbD_\dalpha Y_{a_1\ldots a_n} = \bD_\dalpha Y_{a_1 \ldots a_n} + n f_{[a_1 |bc}\bA_{\dalpha b}Y_{c| a_2 \ldots a_n]}, \;\; \nn \\
&&\mbox{where} \;\;
f_{abc}A_{\alpha c} = \big(e^{-\im \bOmega}\big)_{ac}D_\alpha\big( e^{\im
\bOmega}\big)_{cb}, \;\; f_{abc}\bA_{\dalpha c} = \big(e^{-\im
\Omega}\big)_{ac}\bD_\dalpha \big( e^{\im \Omega}\big)_{cb}.
\eea
It
is useful to note that, as a consequence of \p{cDcbD}, $A_{\alpha
a}$ and $\bA_{\dalpha a}$ transform as
\be
\label{Atrans} \delta
A_{\alpha a} = -D_\alpha k_a + f_{abc}k_b A_{\alpha c} = -\cD_\alpha
k_a, \;\; \delta \bA_{\dalpha a} = -\bD_\dalpha k_a + f_{abc}k_b
\bA_{\dalpha c} = -\cbD_\dalpha k_a.
\ee
Therefore, for spinor
covariant derivatives of the fields the transformation law is
\be\label{Dtrans} \delta \cD_\alpha Y_{a_1 \ldots a_n} = \cD_\alpha
\delta Y_{a_1 \ldots a_n} - n f_{[a_1 |m n} \cD_\alpha k_m Y_{n|a_2
\ldots a_n]}, \;\; \delta \cbD_\dalpha Y_{a_1 \ldots a_n} =
\cbD_\dalpha \delta Y_{a_1 \ldots a_n} - n f_{[a_1 |m n}
\cbD_\dalpha k_m Y_{n|a_2 \ldots a_n]}.
\ee

The covariant space-time derivative, acting on the superfields, then can be defined via the relation
 $\big\{ \cD_\alpha, \cbD_\dalpha \big\} =-2\im \cD_{\alpha\dalpha}$. These derivatives satisfy the algebra
\bea\label{deralg}
&\big\{ \cD_\alpha, \cD_\beta \big\} =0, \;\;  \big\{ \cD_\alpha, \cD_\beta \big\} =0,& \nn \\
&\big[ \cD_{\alpha\dalpha}, \cD_\beta \big]X_{a_1 \ldots a_n} = -2 n \epsilon_{\alpha\beta} f_{[a_1 |bc}\cbW_{\dalpha b}X_{c| a_2 \ldots a_n]}, \;\; \big[ \cD_{\alpha\dalpha}, \cbD_\dbeta \big]X_{a_1 \ldots a_n} = -2 n \epsilon_{\dalpha\dbeta} f_{[a_1 |bc}\cW_{\alpha b}X_{c| a_2 \ldots a_n]},& \;\; \nn \\
&\big[ \cD_{\alpha\dalpha}, \cD_{\beta\dbeta} \big]X_{a_1 \ldots
a_n} = -\im n \epsilon_{\alpha\beta} f_{[a_1 |bc
}\cD_{(\dalpha}\cbW_{\dbeta) b} X_{c| a_2 \ldots a_n]} - \im n
\epsilon_{\dalpha\dbeta} f_{[a_1 |bc }\cD_{(\alpha}\cW_{\beta) b}
X_{c| a_2 \ldots a_n]}.&
\eea
Since the anticommutator of two derivatives of the same chirality vanishes, one can consistently define the chiral
and antichiral fields. The objects $\cW_{\alpha a}$ and
$\cbW_{\dalpha a}$ transform covariantly under the $k$
supergroup, and are, therefore, the field strengths of the
Yang-Mills multiplet. They satisfy relations \bea\label{cWprop}
\cbD_{\dalpha} \cW_{\alpha a}=0, \;\; \cD_{\alpha}\cbW_{\dalpha a}
=0, \;\; \cD^\alpha \cW_{\alpha a} = \cbD_{\dalpha}\cbW^{\dalpha}_a.
\eea

\subsection{Non-Abelian superfield tensor hierarchy}
The introduced objects make it possible to write down the superfield
transformation laws of the tensor hierarchy. To describe our system,
we introduce the generic real bosonic superfields $U$
and $S_{ab}$ for the $3$-tensor and the vector, respectively, covariantly
chiral fermions $\chi_{\alpha a}$, $\bchi_{\dalpha a}$ for the 2-tensor
and chiral bosonic superfields $X_{abc}$, $\bX_{abc}$ for the scalars.
Note that even though the multiplets introduced to describe $3$-tensor
and $2$-tensor fields contain bosonic fields, it is clear from the
discussion of Abelian multiplets that they are gauge invariant and
cannot be used to describe scalar fields involved in the bosonic
tensor system. Therefore, scalar fields have to be introduced via
chiral superfields. This effectively doubles the number of the
original scalars and induces complicated interactions, as will be seen
below.

The structure of the superfield transformation laws is determined by their
similarity to the bosonic ones \p{Btrans}. The deformation of the Abelian
bosonic transformations to non-Abelian ones effectively proceeds by
replacing derivatives with covariant ones and adding terms with
Yang-Mills field strengths and structure constants. Therefore, one
can postulate the following gauge transformations of superfields:
\bea\label{sftr}
\delta U &=& D{}^\alpha \Xi_\alpha + \bD_{\dalpha} \bXi^\dalpha + 3\kappa^{-1} \big( \cW_{\alpha a}\cD^{\alpha}\Lambda_a + \cbW^{\dalpha}_a \cbD_{\dalpha}\Lambda_a - \cbD_{\dalpha}\cbW^\dalpha_a \Lambda_a   \big), \nn \\
\delta \chi_{\alpha a } &=& \im \cbD^2 \cD_\alpha \Lambda_a + 8 \kappa^{-1}\cW_{\alpha b}\Sigma_{ab} + f_{abc}k_b \chi_{\alpha c}, \nn \\
\delta \bchi_{\dalpha a } &=& -\im \cD^2 \cbD_\dalpha \Lambda_a + 8 \kappa^{-1}\cbW_{\dalpha b}\bSigma_{ab}  + f_{abc}k_b \bchi_{\dalpha c}, \nn \\
\delta S_{ab} &=& \Sigma_{ab} + \bSigma_{ab} + \kappa f_{abc}\Lambda_c +2 f_{[a|mn}k_m S_{n|b]}, \;\; \\
\delta X_{abc} &=& -3\kappa f_{[ab|d}\Sigma_{d|c]} +3 f_{[a|mn}k_m X_{n|bc]}, \nn \\
\delta \bX_{abc} &=& -3\kappa f_{[ab|d}\bSigma_{d|c]} +3 f_{[a|mn}k_m \bX_{n|bc]}.\nn
\eea
They preserve the covariant chirality conditions $\cD_\alpha \bchi_{\dalpha a}=0$, $\cbD_\dalpha \chi_{\alpha a}=0$, $\cD_\alpha \bX_{abc}=0$, $\cbD_\dalpha X_{abc}=0$ provided that
\be\label{chirparam}
\cD_\alpha \bSigma_{ab} =0, \;\; \cbD_\dalpha \Sigma_{ab} =0, \;\; D_\alpha \bXi_{\dalpha}=0, \;\; \bD_\dalpha \Xi_\alpha=0,
\ee
by analogy with the Abelian case. The parameter $\Lambda_a$ is, in contrast, an arbitrary real superfield.

The objects that covariantly transform under \p{sftr} read
\bea\label{fieldstr}
L &=& \cD^2 U -3\im \kappa^{-1} \cbW^{\dalpha}_a \bchi_{\dalpha a}, \;\; \cD_\alpha L =0, \nn \\
\bL&=& \cbD^2 U  +3\im \kappa^{-1} \cW_{\alpha a} \chi{}^\alpha_a, \;\; \cbD_\dalpha \bL =0, \nn \\
L_a &=& \cD^\alpha \chi_{\alpha a} + \cbD_\dalpha \bchi^\dalpha_a +8\kappa^{-1} \big( \cW_{\alpha b} \cD^\alpha S_{ab} + \cbW^{\dalpha}_b \cbD_{\dalpha}S_{ab} - \cbD_\dalpha \cbW^{\dalpha}_b S_{ab} \big), \nn \\
\Psi_{\alpha ab} &=& \cbD^2 \cD_\alpha S_{ab} + 8\im \kappa^{-1}\cW_{\alpha c} X_{abc} + \im \kappa f_{abc}\chi_{\alpha c}, \;\; \cbD_\dalpha \Psi_{\alpha ab} =0,  \\
\bPsi_{\dalpha ab} &=& \cD^2 \cbD_\dalpha S_{ab} - 8\im \kappa^{-1}\cbW_{\dalpha c} \bX_{abc} - \im \kappa f_{abc}\bchi_{\dalpha c}, \;\; \cD_\alpha \bPsi_{\dalpha ab} =0,\nn \\
\Phi_{abc} &=& X_{abc}+\bX_{abc}+ 3\kappa f_{[ab|d}S_{d|c]},\nn \\
L_{abcd} &=& - 6\kappa f_{[ab|m}X_{m|cd]}, \nn \\
\bL_{abcd} &=& -6 \kappa f_{[ab|m}\bX_{m|cd]}. \nn
\eea
It can be
noted that $L$, $\bL$, $L_a$, $\Psi_{\alpha ab}$, $\bPsi_{\dalpha
ab}$ are generalizations of the Abelian field strengths, while the
last three have no Abelian analogs and exist solely due to special
transformations assumed for chiral multiplets. The general structure
of terms in these field strengths is evidently similar to that of the
bosonic ones \p{HB}.

It should be noted that the structure of the $U$ transformation law
is partially determined by the need to obtain chiral field strengths
for $U$. As $\cbW^{\dalpha}_a \bchi_{\dalpha a}$ and $\cW_{\alpha a}
\chi{}^\alpha_a$ are the only terms of proper chirality that can be
added to $\cD^2 U$ and $\cbD^2 U$, to ensure the invariance of $L$ and
$\bL$ it is necessary to include the term $\sim \cbD_\dalpha
\cbW^{\dalpha}_a$, which has no analog in the bosonic transformation
law.

The field strengths satisfy the Bianchi identities that are
generalizations of the Abelian ones. In addition to the chirality
conditions on $L$, $\bL$ \p{fieldstr}, these are
\bea\label{BIids}
\cD^2 L_a =  8 \kappa^{-1} \cbW{}^\dalpha_b \bPsi_{\dalpha ab}, \;\; \cbD^2 L_a = 8\kappa^{-1} \cW_{\alpha b}\Psi{}^{\alpha}_{ab}, \;\; \nn \\
\cD^{\alpha}\Psi_{\alpha ab} - \cbD_{\dalpha}\bPsi^{\dalpha}_{ab} = \im \kappa f_{abc}L_{c} -8\im \kappa^{-1}
\cW_{\alpha c}\cD^\alpha \Phi_{abc} -8\im \kappa^{-1} \cbW^{\dalpha}_c \cbD_\dalpha \Phi_{abc} +8\im \kappa^{-1} \cbD_\dalpha \cbW^{\dalpha}_{c}\Phi_{abc}.
\eea

\subsection{Gauge algebra}
Being a direct generalization of the bosonic ones, the transformations of superfields \p{sftr} can be expected to form a nontrivial algebra.
The most useful check of this is the closure of the algebra on the linear multiplet fermionic potential $\chi_{\alpha a}$. The transformation of $\chi_{\alpha a}$ with parameters $\Lambda^{(i)} = \big\{ \Lambda^{(i)}_a, \Sigma^{(i)}_{ab}, k^{(i)}_{a}  \big\}$ reads
\be\label{chitr}
\delta_{i}\chi_{\alpha a} = \im \cbD^2 \cD_\alpha \Lambda^{(i)}_a + 8 \kappa^{-1}\cW_{\alpha b}\Sigma^{(i)}_{ab} + f_{abc}k^{(i)}_b \chi_{\alpha c}.
\ee
To evaluate $\delta_1 \delta_2 \chi_{\alpha a}$ properly, one should take into account that the parameters $\Sigma^{(i)}_{ab}$ are covariantly chiral, $\cbD_\dalpha \Sigma^{(i)}_{ab}=0$ and this condition should be preserved by the algebra. As this constraint has an explicit solution, $\Sigma_{ab} = \big( e^{-\im \Omega}  \big)_{ac}\big( e^{-\im \Omega}  \big)_{bd}{\widehat \Sigma}_{cd}$, where $\bD_\dalpha {\widehat \Sigma}_{ab}=0$, one can use ${\widehat \Sigma}_{ab}=0$ as a truly independent parameter, or, equivalently, assume that covariantly chiral $\Sigma_{ab}$ experiences a Yang-Mills transformation
\bea\label{deltaSigma}
\delta_1 \Sigma^{(2)}_{ab} = \delta_1 \big( e^{-\im \Omega}  \big)_{ac}\big( e^{-\im \Omega}  \big)_{bd}{\widehat \Sigma}^{(2)}_{cd} +  \big( e^{-\im \Omega}  \big)_{ac} \delta_1 \big( e^{-\im \Omega}  \big)_{bd}{\widehat \Sigma}^{(2)}_{cd} = \nn \\
= f_{amn}k^{(1)}_m \Sigma^{(2)}_{nb} +  f_{bmn}k^{(1)}_m \Sigma^{(2)}_{an} - f_{amn} \tilde{\lambda}^{(1)}_m \Sigma{}^{(2)}_{nb}  - f_{bmn} \tilde{\lambda}^{(1)}_m \Sigma{}^{(2)}_{an},
\eea
where $\tilde{\lambda}^{(1)}_m = \big( e^{-\im \Omega}  \big)_{mp}\lambda^{(1)}_p$ is the covariantized version of a chiral parameter appearing in \p{Omegatr}. To derive this relation, one should use the invariance of the $f_{abc}$ tensor, $f_{mnp}\big( e^{-\im \Omega} \big)_{am} \big( e^{-\im \Omega} \big)_{bn} \big( e^{-\im \Omega} \big)_{cp} = f_{abc}$.

Using the results \p{deltaSigma} and \p{Dtrans} to calculate the second transformation of $\chi_{\alpha a}$ \p{chitr}, one finds that
\bea\label{d1d2chi}
\delta_1 \delta_2 \chi_{\alpha a} &=& - \im \cbD^2 \cD_\alpha \big(f_{amn}k_m^{(1)} \Lambda_n^{(2)}\big) + \im f_{amn}\big(  k_m^{(1)} \cbD^2 \cD_\alpha \Lambda_n^{(2)} +  k_m^{(2)} \cbD^2 \cD_\alpha \Lambda_n^{(1)}\big)+ f_{abc}f_{cmn} k_m^{(1)}k_b^{(2)}\chi_{\alpha n}+ \nn \\
&& +8\kappa^{-1} \cW_{\alpha b}  f_{amn} \big( k_m^{(1)} \Sigma_{nb}^{(2)} + k_m^{(2)} \Sigma_{nb}^{(1)} \big) -8 \kappa^{-1}\cW_{\alpha b} \big(f_{amn} \tilde{\lambda}_m^{(1)} \Sigma_{nb}^{(2)} + f_{bmn} \tilde{\lambda}_m^{(1)} \Sigma_{an}^{(2)} \big).
\eea
As many terms are symmetric under the exchange $(1)\leftrightarrow (2)$, one can, using the Jacobi identity, bring the commutator  $\big[ \delta_1 , \delta_2 \big]\chi_{\alpha a} $ to the form
\bea\label{d1d2chi2}
\big[ \delta_1 , \delta_2 \big]\chi_{\alpha a} &=& -f_{acn}f_{cmb}k_b^{(1)}k_m^{(2)}\chi_{\alpha n }+ 8\kappa^{-1}\cW_{\alpha b} \big( -2 f_{[a|mn} \tilde{\lambda}_m^{(1)}\Sigma_{n|b]}^{(2)} + 2 f_{[a|mn} \tilde{\lambda}_m^{(2)}\Sigma_{n|b]}^{(1)}  \big) - \nn \\
&&-\im \cbD^2 \cD_\alpha \big( f_{amn} k_m^{(1)}\Lambda_{n}^{(2)} -  f_{amn} k_m^{(2)}\Lambda_{n}^{(1)} \big).
\eea
It evidently has the same structure as $\delta \chi_{\alpha a}$. The corresponding parameters can be taken as
\bea\label{alg1}
k_a^{(3)} &=& - f_{abc}k_b^{(1)}k_c^{(2)}, \nn \\
\Lambda_a^{(3)} &=& - f_{abc}\big( k_b^{(1)}\Lambda_c^{(2)} - k_b^{(2)}\Lambda_c^{(1)}\big), \\
\Sigma_{ab}^{(3)} &=&  -2 f_{[a|mn} \tilde{\lambda}_m^{(1)}\Sigma_{n|b]}^{(2)} + 2 f_{[a|mn} \tilde{\lambda}_m^{(2)}\Sigma_{n|b]}^{(1)}. \nn
\eea
Accompanied by the conjugate relation
\be\label{alg2}
\bSigma_{ab}^{(3)} =  -2 f_{[a|mn} \tilde{\bar{\lambda}}_m^{(1)}\Sigma_{n|b]}^{(2)} + 2 f_{[a|mn} \tilde{\bar{\lambda}}_m^{(2)}\bSigma_{n|b]}^{(1)}
\ee
and relations for covariantly chiral parameters, which can be obtained by studying the infinitesimal version of \p{Omegatr},
\be\label{alg3}
\tilde{\lambda}_a^{(3)} =- f_{abc}\tilde{\lambda}_b^{(1)} \tilde{\lambda}_c^{(2)}, \;\; \tilde{\bar{\lambda}}_a^{(3)} = -f_{abc}\tilde{\bar{\lambda}}_b^{(1)} \tilde{\bar{\lambda}}_c^{(2)},
\ee
they form the complete algebra, as the same relations can be found for all the fields. The algebra \p{alg1}, \p{alg2}, \p{alg3} is structurally similar to the bosonic one, with gauge shifts commuting with each other but transforming under the Yang-Mills algebra. The shifts of the $U$ superfield parameterized by $\Xi_\alpha$ and $\bXi_{\dalpha}$ form an Abelian superalgebra.

Let us stress that the presence of the $\Omega$, $\bar\Omega$ potentials and chiral Yang-Mills transformations is crucially important for the closure of the gauge algebra. A naive calculation that does not take into account the chirality of the $\Sigma_{ab}$, $\bSigma_{ab}$ parameters leads to the relation
\be\label{wrong}
\Sigma_{ab}^{\prime} =  -2 f_{[a|mn} k_m^{(1)}\Sigma_{n|b]}^{(2)} + 2 f_{[a|mn} k_m^{(2)}\Sigma_{n|b]}^{(1)}
\ee
which can be easily obtained, as the superfield transformations are a generalization of the bosonic ones. But it is not correct, as $\cbD_\dalpha \Sigma_{ab}^{\prime} \neq 0$, while the chirality constraint has no analog in the bosonic system. It is difficult to take into account the covariant chirality constraint, and its explicit solution requires the introduction of $\Omega$ potentials. Let us also note that in such an approach it becomes possible to describe the algebra in terms of chiral transformations entirely by imposing the gauge-fixing condition $\mbox{Re}\Omega =0$, so that the Yang-Mills multiplet will be described in the usual way by the real superfield $V =\mbox{Im}\Omega$. It is not possible to avoid chiral transformations by gauge-fixing, and they are more fundamental for ${\cal N}=1$, $d=4$ Yang-Mills theory. As $k$ transformations that preserve $\mbox{Re}\Omega =0$ are $V$ dependent \cite{ivanovSYM,ivanovSYM2}, it is also difficult to treat the system using Noether's procedure, and the use of $\Omega$ potentials to introduce the Yang-Mills multiplet is optimal in this case.

\subsection{Reducibility of transformations}
Based on the analogy with the bosonic case, one can suggest that transformations \p{sftr} are reducible, which means that there exists a certain nontrivial set of parameters for which the transformations \p{sftr} are exactly zero.

As in the bosonic case, this set can include the shifts parameterized by $\Xi_\alpha$, $\bXi_\dalpha$, $\Lambda_a$, $\Sigma_{ab}$, $\bSigma_{ab}$ but not Yang-Mills transformations. This is because the system contains objects, such as gauge fields $A_{\alpha a}$, $\bA_{\dalpha a}$ which transform only under the Yang-Mills \p{Atrans}, $\delta A_{\alpha a} = -\cD_\alpha k_a$, $\delta \bA_{\dalpha }= -\cbD_\dalpha k_a$. If both  $\delta A_{\alpha a}$ and $\delta \bA_{\dalpha }$ are zero, the $k_a$ parameter has to satisfy a series of relations
\be\label{kzero}
\cD_\alpha k_a =0, \;\; \cbD_\dalpha k_a=0 \;\; \Rightarrow \;\; \cD_A k_a = -\frac{\im}{4}(\tilde{\sigma_A})^{\dalpha\alpha}\big\{ \cD_\alpha, \cbD_\dalpha \big\} k_a =0 \;\;\Rightarrow \;\; \big[ \cD_A , \cD_B \big]k_a = -f_{abc}\cF_{ABb}k_c =0,
\ee
which implies $k_a =0$ if the Yang-Mills field strength is non-trivial. Therefore, we should consider the transformations excluding the $k_a$ ones.

The trivial transformation of $\chi_{\alpha a}$ can be expected to generalize the Abelian case,  in which $\delta \chi_\alpha =0$ for $\Lambda = \omega + \bar\omega$, $\bD_\dalpha \omega =0$, $D_\alpha \bar\omega =0$. Essentially, in the Abelian case $\chi_\alpha$ acquires a shift by an ``electromagnetic field strength'' built from a gauge parameter, which is zero if this parameter structurally resembles the gauge transformation in supersymmetric electrodynamics. By analogy, for the non-Abelian field one can assume that $\Lambda_a$ for the trivial transformation is
\be\label{Lambdatriv}
\Lambda^{triv}_a = \omega_a + \bar\omega_a, \;\; \cbD_\dalpha \omega_a =0, \;\; \cD_\alpha \bar\omega_a =0.
\ee
Though
\be\label{Dlambdatriv}
\im \cbD^2 \cD_\alpha \Lambda^{triv}_a = \im \cbD^2 \cD_\alpha \big( \omega_a + \bar\omega_a  \big) =8 f_{abc}\cW_{\alpha b} \omega_c \neq 0,
\ee
this can be compensated by choosing
\be\label{Sigmatriv}
\Sigma^{triv}_{ab} = -\kappa f_{abc}\omega_c \;\; \Rightarrow \bSigma^{triv}_{ab} = -\kappa f_{abc}\bar\omega_c.
\ee
For gauge parameters given by \p{Lambdatriv}, \p{Sigmatriv} transformations $\delta S_{ab}$, $\delta X_{abc}$, $\delta \bX_{abc}$ are exactly zero, similarly to the bosonic case, solely due to algebraic reasons. The transformation of $U$ with these parameters is not zero, but
\be\label{Xitriv1}
\delta U = D^\alpha \Xi_\alpha +\bD_\dalpha \bXi^{\dalpha} -3\kappa^{-1} D^\alpha \big( \cW_{\alpha a}\omega_a \big) - 3\kappa^{-1}\bD_\dalpha \big( \cbW^{\dalpha}_{ a}\bar\omega_a \big).
\ee
and $\omega$ transformation should be compensated by choosing $\Xi_\alpha$. Moreover, due to the identity $D^\alpha \bD^2 D_\alpha = \bD_\dalpha D^2 \bD^{\dalpha}$ there is a trivial transformation affecting $\Xi_\alpha$, $\bXi_\dalpha$ only,
\be\label{Xitriv2}
\Xi_\alpha^{triv} = \im \bD^2 D_\alpha \gamma + 3\kappa^{-1}\cW_{\alpha a} \omega_a, \;\; \bXi_\dalpha^{triv} =  -\im D^2 \bD_\dalpha \gamma + 3\kappa^{-1}\cbW_{\dalpha a} \bar\omega_a.
\ee
This new trivial transformation is structurally similar to the gauge transformation of the Abelian linear multiplet.

\section{The superfield and component actions}
Given the similarity between the transformations \p{sftr} and \p{Btrans}, the bilinearity of the action with respect to the tensor hierarchy fields and the exact gauge invariance of the Lagrangian suggest that the supersymmetric generalization of \p{bosact} is given by the simplest combination of gauge-invariant supersymmetric actions for each multiplet, plus the term involving chiral multiplet invariants $L_{abcd}^2$, $\bL_{abcd}^2$:
\bea
S_{tot}&=& S_3 +S_2 + S_1 +S_0 + S_{mass} + S_W, \label{actiontot} \\
S_3&=&\beta_3 \int d^4 x d^4 \theta L \bL, \label{action3} \\
S_2&=& -\beta_2 \int d^4 x d^4 \theta L_a^2, \label{action2} \\
S_1 &=& -\beta_1 \left(  \int d^4 x d^2\theta \Psi^\alpha_{ab} \Psi_{\alpha ab} + \int d^4 x d^2\bar\theta \bPsi_{\dalpha ab} \bPsi^{\dalpha}_{ ab} \right), \label{action1} \\
S_0 &=&\beta_0 \int d^4 x d^4 \theta \Phi_{abc}^2, \label{action0} \\
S_{mass} &=& \im \beta_{mass}   \int d^4 x d^2\theta L_{abcd}^2 - \im {\bar\beta}_{mass}\int d^4 x d^2\bar\theta\bL_{abcd}^2, \label{actionmass} \\
S_W &=& -\beta_W \left(  \int d^4 x d^2\theta \cW^\alpha_{a} \cW_{\alpha a} + \int d^4 x d^2\bar\theta \cbW_{\dalpha a} \cbW^{\dalpha}_{ a} \right).\label{actionW}
\eea
All the actions above are straightforward generalizations of the Abelian ones.

To calculate the component supersymmetric actions, one should define the superfield components. We find it preferable to define them via
\bea\label{sfcomps}
\mbox{3-form multiplet}:&&\;\; L = L|, \;\; \bL = \bL|, \;\; \psi_\alpha = D_\alpha \bL|, \;\; \bpsi_\dalpha = \bD_\dalpha L|, \;\; K = \bD^2 L|+ D^2 \bL|, \\
&& \big[ D_\alpha, \bD_{\dalpha}  \big] U| -3\im \kappa^{-1} \big(  \cbW_{\dalpha a}\chi_{\alpha a} + \cW_{\alpha a}\bchi_{\dalpha a} \big)| + 24\im \kappa^{-2}\cW_{\alpha a}\cbW_{\dalpha b}S_{ab}|=  \big( \sigma{}^D \big)_{\alpha\dalpha}\epsilon_{ABCD}B^{ABC}, \nn \\
\mbox{linear multiplet}:&&\;\; L_a = L_a|, \;\; \psi_{\alpha a} = D_\alpha L_a|, \;\; \bpsi_{\dalpha a} = \bD_\dalpha L_a|, \;\; \nn\\ &&2\big(\sigma^{AB} \big)_{\alpha\beta} B_{ABa} =-\im B_{(\alpha\beta)} = \cD_{(\alpha}\chi_{\beta)a}| +8\kappa^{-1} \cW_{(\alpha b} \cD_{\beta)}S_{ab}| -4\kappa^{-1} \cD_{(\alpha}\cW_{\beta) b}S_{ab}|, \nn \\
\mbox{vector multiplet}:&& \;\; \psi_{\alpha ab} = \Psi_{\alpha ab}|, \;\; \bpsi_{\dalpha ab} = \bPsi_{\dalpha ab}|, \;\; \big(\sigma{}^A \big)_{\alpha\dalpha} B_{Aab} = \big[ D_\alpha, \bD_{\dalpha}  \big]S_{ab}|, \nn \\
&& K_{ab} = \cD^\alpha \Psi_{\alpha ab}|+ \cbD_\dalpha \bPsi^{\dalpha}_{ab} |, \nn \\
\mbox{chiral multiplet}:&& \;\; \Phi_{abc} = \Phi_{abc}|, \;\; B_{abc} =2\im \big(X_{abc}-\bX_{abc}\big)|, \;\; \psi_{\alpha abc} = \cD_\alpha \Phi_{abc}|, \;\; \bpsi_{\dalpha abc} = \cbD_\dalpha \Phi_{abc}|,\;\; \nn \\
&& K_{abc} = \cD^2 \Phi_{abc}|, \;\; \bK_{abc} = \cbD^2 \Phi_{abc}|,\nn \\
\mbox{Yang-Mills multiplet}:&& \cW_{\alpha a} = \cW_{\alpha a} |, \;\; \cbW_{\dalpha a} = \cbW_{\dalpha a} |, \;\; K_a = \cD{}^\alpha \cW_{\alpha a} |= \cbD_\dalpha \cbW^\dalpha_a|, \;\; \nn \\
&&\cD_{(\alpha}\cW_{\beta)a}| = -\im \big(\sigma^{AB} \big)_{\alpha\beta}\cF_{ABa}, \;\; \cbD_{(\dalpha}\cbW_{\dbeta)a}| = \im \big(\tilde{\sigma}{}^{AB} \big)_{\dalpha\dbeta}\cF_{ABa}. \nn
\eea
Essentially, the component content matches the one expected for a similar number of the Abelian superfields, and all the terms that are encountered in the calculation of the component version of $S_{tot}$ \p{actiontot} can be written using \p{sfcomps}. The advantage of this definition is that it keeps as many components as possible gauge-covariant. In particular, all the fermions and auxiliary fields in the system are covariant, as well as the scalars $L$, $\bL$, $L_a$, $\Phi_{abc}$ that are linked to the gauge fields by supersymmetry. The definition of the component gauge fields may seem arbitrary, but is convenient for exact calculations and is explained by the symmetry. For example, using the transformation law \p{sftr} one can find that
\bea\label{deltaDbDS}
\delta \big[ D_\alpha, \bD_{\dalpha} \big]S_{ab}| &=&2f_{[amn}k_m  \big[ D_\alpha, \bD_{\dalpha} \big]S_{n|b]}| + \big[ D_\alpha, \bD_{\dalpha} \big]\big( \Sigma_{ab} +\bSigma_{ab}+ \kappa f_{abc}\Lambda_c  \big)| = \nn \\
&=& 2f_{[amn}k_m  \big[ D_\alpha, \bD_{\dalpha} \big]S_{n|b]}| + \nabla_{\alpha\dalpha}\big( 2\im \Sigma_{ab}-2\im \bSigma_{ab}   \big)| + \kappa f_{abc}\big[ D_\alpha, \bD_{\dalpha} \big]\Lambda_{c}|,
\eea
which coincides with \p{Btrans} if one identifies
\be\label{paramdef}
k_m| =\lambda_m, \;\; \big( 2\im \Sigma_{ab}-2\im \bSigma_{ab}   \big)| = \Lambda_{ab}, \;\; \big[ D_\alpha, \bD_{\dalpha} \big]\Lambda_{c}| = \big( \sigma^A \big)_{\alpha\dalpha} \Lambda_{Ac}.
\ee
Similarly, one can find for $\delta B_{ABa}$ \p{sfcomps}
\bea\label{deltaBABa}
2\big(\sigma^{AB} \big)_{\alpha\beta} \delta B_{ABa} &=& 2 f_{abc}k_b | \big(\sigma^{AB} \big)_{\alpha\beta} B_{ABc} -2 \cD_{(\alpha\dalpha}\big[ \cD_{\beta)}, \cbD^\dalpha   \big]\Lambda_a | +4\im \kappa \cD_{(\alpha} \cW_{\beta)b}\big( \Sigma_{ab}-\bSigma_{ab}   \big) = \nn \\
&=& 2\big(\sigma^{AB} \big)_{\alpha\beta} \big( f_{abc}k_b B_{ABc} +2 \nabla_{[A} \Lambda_{B]} - \kappa^{-1}\cF_{ABb}\Lambda_{ab}   \big),
\eea
just as in \p{Btrans}. Therefore, one should expect that fields that shift under gauge transformations would enter the component supersymmetric action through the covariant quantities \p{HB}. For example, one can show by direct calculation that
\bea\label{D2L}
\big( D{}^2\bL  - \bD^2 L \big) |&=& -2\im \epsilon^{ABCD}H_{ABCD} + 6\im \kappa^{-1}K_a L_a  -6\im\kappa^{-1}\big( \cW_{\alpha a}\psi^\alpha_a + \cbW^\dalpha_a \bpsi_{\dalpha a}  \big), \nn \\
\big[ \cD_\alpha, \cbD_\dalpha\big]L_a | &=& \frac{8}{3}  \big(\sigma_{D} \big)_{\alpha\dalpha} \epsilon^{ABCD}H_{ABCa}+ 8 \kappa^{-1} \big( \cW_{\alpha b} \bpsi_{\dalpha ab}  - \cbW_{\dalpha b} \psi_{\alpha ab}\big) +64\im \kappa^{-2}\cW_{\alpha b}\cbW_{\dalpha c}\Phi_{abc}, \nn \\
\cD_{(\alpha}\Psi_{\beta)ab} |&=& -2\im \big( \sigma^{AB}  \big)_{\alpha\beta} H_{ABab} -8\im \kappa^{-1}\cW_{(\alpha c}\psi_{\beta)abc} +4 \kappa^{-1}\big( \sigma^{AB}  \big)_{\alpha\beta} \cF_{ABc}\Phi_{abc},  \\
\cbD_{(\dalpha}\bPsi_{\dbeta)ab}| &=& 2\im \big(  {\tilde\sigma}{}^{AB} \big)_{\dalpha\dbeta}H_{ABab} +4 \kappa^{-1}\big(  {\tilde\sigma}{}^{AB} \big)_{\dalpha\dbeta}\cF_{ABc}\Phi_{abc} +8\im \kappa^{-1} \cbW_{(\dalpha c}\bpsi_{\dbeta)abc}, \nn \\
\big[ \cD_\alpha, \cbD_{\dalpha}  \big]\Phi_{abc}| &=& \big( \sigma^A \big)_{\alpha\dalpha} H_{Aabc}. \nn
\eea
Other results of the action of covariant derivatives on superfield strengths can be calculated with the help of the Bianchi identities \p{BIids}.

The complete component action \p{actiontot} turns out to be rather complicated, and we present it in the appendix without eliminating the auxiliary fields, and we consider here only the bosonic part of the action. Neglecting the fermions in the actions \p{action3comp}, \p{action2comp2}, \p{action1comp}, \p{action0comp}, \p{actionmasscomp}, \p{actionWcomp} one finds $S_{tot}=S_3 +S_2 + S_1 +S_0 + S_{mass} + S_W$, where
\bea\label{action3bos}
S_3 &=& \beta_3 \int d^4 x \Big\{ -16 \partial_A L \partial{}^{A}\bL + \frac{1}{4} K^2 -24 H_{ABCD}H^{ABCD} -\nn \\
&&- 6\kappa^{-1}\epsilon^{ABCD} H_{ABCD}K_a L_a +9\kappa^{-2} \big( K_a L_a\big )^2   \Big\}, \nn \\
S_2 &=& -\beta_2 \int d^4 x \Big\{8\nabla_{A}L_a \nabla^{A}L_a +\frac{256}{3}H_{ABC a}H^{ABC}_a-8\kappa^{-1}K_a K_{ab}L_b- 64\kappa^{-1} \cF^{AB}_b H_{ABab}L_a \Big\}, \nn \\
S_1 &=& -\beta_1 \int d^4 x \Big\{ 16 H^{AB}_{ab}H_{ABab} -64 \kappa^{-2} \cF^{AB}_c\cF_{ABd}\Phi_{abc}\Phi_{abd}+32 \kappa^{-1} \epsilon^{ABCD} H_{ABab}\cF_{CDc}\Phi_{abc}- \nn \\
 && - \frac{1}{2} K_{ab}^2 + \frac{1}{2} \big( \kappa f_{abc}L_c + 8\kappa^{-1} K_c \Phi_{abc}\big)^2  \Big\}, \nn \\
S_0 &=& \beta_0 \int d^4 x \Big\{  -8 \nabla_A \Phi_{abc}\nabla{}^A\Phi_{abc} -2H_{Aabc}H{}^A_{abc} +2K_{abc}\bK_{abc}  -4\kappa^{-1} K_{a}H_{abcd}\Phi_{bcd} \Big\}, \nn \\
S_{mass}&=& \int d^4 x \Big\{ -12 \im \beta_{mass} \kappa f_{abm}K_{mcd} \, L_{abcd} +12 \im {\bar \beta}_{mass} \kappa f_{abm}\bK_{mcd}\bL_{abcd}  \Big\}, \nn \\
S_W&=&-\beta_W \int d^4 x \Big\{ 4 \cF_{AB a}\cF^{AB}_a -2 K_a^2   \Big\}.
\eea
Thus the component $S_{tot}$ contains auxiliary fields $K$, $K_a$, $K_{ab}$, $K_{abc}$, $\bK_{abc}$ which should be eliminated using their algebraic equations of motion. Varying the sum with respect to $K$, one finds just $K=0$. The equations of motion for $K_{abc}$ and $\bK_{abc}$ do not contain other auxiliary fields
\bea\label{Kabceom}
\frac{\delta S_{tot}}{\delta K_{abc}} = 2\beta_0 \bK_{abc}-12\im \beta_{mass} \kappa f_{[a|mn}L_{mn|bc]}=0, \nn \\
\frac{\delta S_{tot}}{\delta \bK_{abc}} = 2\beta_0 K_{abc}+12\im {\bar\beta}_{mass} \kappa f_{[a|mn}\bL_{mn|bc]}=0.
\eea
Eliminating $K_{abc}$ and $\bK_{abc}$ using these equations, one adds to the action the term
\bea\label{Kabcexcl}
&&-\frac{72 \beta_{mass}{\bar\beta}_{mass} }{\beta_0}\kappa^2f_{[a|mn}L_{mn|bc]}f_{[a|pq}\bL_{pq|bc]}=\nn \\
&&= -\frac{18 \beta_{mass}{\bar\beta}_{mass}  }{\beta_0} \kappa^2\big( f_{[a|mn}\Phi_{mn|bc]}   \big)^2 -\frac{9 \beta_{mass}{\bar\beta}_{mass} }{2\beta_0}\kappa^2\big( f_{[a|mn}H_{mn|bc]}   \big)^2, \nn \\
&&\Phi_{abcd} =- 6\kappa f_{[ab|m}\Phi_{m|cd]}= L_{abcd}+\bL_{abcd}.
\eea

The equation for $K_{ab}$
\be\label{Kabeom}
\frac{\delta S_{tot}}{\delta K_{ab}} =\beta_1 K_{ab} + 8 \beta_2 \kappa^{-1}K_{[a}L_{b]}=0
\ee
implies that $K_{ab}$ is proportional to the auxiliary field $K_a$. Excluding $K_{ab}$ by \p{Kabeom}, one can combine all the terms involving $K_a$ into
\bea\label{Katerms}
&&K_a N_a +2\beta_W K_a K_b M_{ab}, \;\; \mbox{where} \nn \\
N_a &=& -6\beta_3 \kappa^{-1}L_a \epsilon^{ABCD}H_{ABCD} -8\beta_1\Phi_{amn}f_{mnp}L_p -4\beta_0 H_{abcd}\Phi_{bcd}, \nn \\
M_{ab}&=& \delta_{ab} \left( 1-\frac{8\beta_2^2 }{\beta_1 \beta_W}\kappa^{-2}L_c^2  \right) - \frac{16\beta_1 }{\beta_W}\kappa^{-2} \Phi_{amn}\Phi_{bmn}+ \left( \frac{9\beta_3}{2\beta_W} + \frac{8\beta_2^2}{\beta_1 \beta_W} \right)\kappa^{-2}L_a L_b.
\eea
As $M_{ab}$ contains $\delta_{ab}$, it is invertible at least for small fields. Therefore, the equation of motion for $K_a$
\be\label{Kaeom}
\frac{\delta}{\delta K_{a}}\big( K_a N_a +2\beta_W K_a K_b M_{ab} \big) = N_a +4\beta_W M_{ab}K_b=0
\ee
induces a term
\be\label{Kaexcl}
-\frac{1}{8\beta_W}\big( M^{-1} \big)_{ab}N_a N_b.
\ee
Thus the total bosonic component action reads
\bea\label{actiontotboscomp}
S_{bostot} &=& \int d^4 x\Big\{ -24 \beta_3 H_{ABCD}H^{ABCD}  - \frac{256}{3}\beta_2 H_{ABC a}H^{ABC}_a- 16\beta_1 H^{AB}_{ab}H_{ABab} -2\beta_0 H_{Aabc}H{}^A_{abc} -\nn \\
&& -16 \beta_3 \partial_A L \partial{}^{A}\bL -8\beta_2 \nabla_{A}L_a \nabla^{A}L_a - \beta_1 \kappa^2 L_c^2-8\beta_0 \nabla_A \Phi_{abc}\nabla{}^A\Phi_{abc}  -4 \beta_W \cF_{AB a}\cF^{AB}_a+ \nn \\
&&+64\beta_2 \kappa^{-1} \cF^{AB}_b H_{ABab}L_a  +64\beta_1 \kappa^{-2} \cF^{AB}_c\cF_{ABd}\Phi_{abc}\Phi_{abd}-32 \beta_1 \kappa^{-1} \epsilon^{ABCD} H_{ABab}\cF_{CDc}\Phi_{abc}   -\nn \\
&&-\frac{18 \beta_{mass}{\bar\beta}_{mass}  }{\beta_0} \kappa^2\big( f_{[a|mn}\Phi_{mn|bc]}   \big)^2 -\frac{9 \beta_{mass}{\bar\beta}_{mass} }{2\beta_0}\kappa^2\big( f_{[a|mn}H_{mn|bc]}   \big)^2 -\frac{1}{8\beta_W}\big( M^{-1} \big)_{ab}N_a N_b\Big\},\nn \\
\eea
where $N_a$ and $M_{ab}$ are given by \p{Katerms} and it was assumed that $f_{amn}f_{bmn}=2\delta_{ab}$.

It can be noted that although the gauge field strengths in the first
line of \p{actiontotboscomp} are similar to those in the bosonic model
\p{bosact}, there are substantial differences. Supersymmetry
induces rather complicated interactions between the gauge fields and
the superpartner scalars. In particular, three terms contain $H_{ABab}$
and the scalars or the Yang-Mills field strength, and $\big( M^{-1}
\big)_{ab}N_a N_b$ includes  terms linear and quadratic in
$H_{ABCD}$. Moreover, the inverse of the $M_{ab}$ matrix \p{Katerms} is
not simple due to the presence of $\Phi_{abc}$ and induces a
non-polynomial interaction.

 The structure of the mass term in the sector of scalar fields
belonging to a chiral multiplet, in particular $B_{abc}$, requires special consideration. Such
a mass term is bilinear in the $B_{abc}$ fields. Although the
superfield invariants that reproduce the kinetic terms for all the
component fields are uniquely determined by the given bosonic action
\p{bosact}, the mass term for the scalar components of the chiral
multiplet arises only after the elimination of the auxiliary fields $K_{abc}$ and
$\bK_{abc}$, provided that the action
includes appropriate bilinear superinvariants that depend on the chiral
superfields.  We have considered only the simplest invariant of this
type, $L_{abcd}^2$ \p{actionmass},  which, after elimination of the
auxiliary fields, produces a term proportional to the square of the
scalar field in the bosonic sector $\sim \big( f_{[a|mn}H_{mn|bc]} \big)^2$.
It should be noted that the chiral integrand $L_{abcd}^2$ is far from unique, as one can construct a number of gauge-invariant
terms by contracting $L_{abcd}$ with structure constants, such as
\be\label{actionmass2}
f_{abp}f_{mnp}L_{abcd}L_{mncd}, \;\;
f_{abr}f_{cds}f_{mnr}f_{pqs} L_{abcd}L_{mnpq}, \;\;
f_{abr}f_{cds}f_{mnt}f_{pqu}f_{rtv}f_{suv}L_{abcd}L_{mnpq} \;\;
\mbox{etc.}
\ee
Moreover, there exists another gauge invariant, not
analogous to the one present in the results of the dimensional
reduction,
\be\label{Lsym} L_{(ab)}= \frac{1}{2}\kappa \big(
f_{amn}X_{mnb} +  f_{bmn}X_{mna}  \big),
\ee
which can be used to construct more chiral integrals on its own
\be\label{actionmass3}
L_{(ab)}^2, \;\; f_{acm}f_{bdm}L_{(ab)}L_{(cd)}, \;\; \ldots
\ee
or together with $L_{abcd}$, such as
\be\label{actionmass4}
f_{abm}f_{cdn}L_{abcd}L_{(mn)}, \;\; \ldots
\ee
This makes the structure of the most general scalar mass term rather complicated, and we do not make an attempt to present here the full classification of all such possible terms. It can be noted, however, that the obtained mass term $\sim \big( f_{[a|mn}H_{mn|bc]} \big)^2$ is not, in general, equal to $H_{abcd}^2$ produced by the dimensional reduction. For general groups, simple combinations of the terms \p{actionmass2}, \p{actionmass3}, \p{actionmass4} do not reproduce the $H_{abcd}^2$ term. However,
 for the simplest non-trivial case of the $SO(4)$ group\footnote{
For $SO(3)\sim SU(2)$ both $H_{abcd}$ and $L_{abcd}$ are zero.} one
can find that indeed
\be\label{SO4} H_{abcd}^2 = \frac{9}{2}\big(
f_{[a|mn}H_{mn|bc]}  \big)^2, \;\; f_{abc}f_{abd}=2\delta_{cd}.
\ee
This does not hold for other low-dimensional groups, such as $SU(3)$
and $SO(5)$. The existence of a mass term similar to the one obtained by
dimensional reduction is possibly related to the fact that the
parent system in this case must be of dimension $10$, for which type
$IIA$ supergravity, containing an interacting $3$-form, exists. The above discussion shows that the supersymmetrization of a given bosonic theory
involves many non-trivial aspects requiring special attention.

\section{Consistency of equations of motion}
For a field theory to describe consistent dynamics, its equations of motion should not have consequences that trivialize the solutions. It is particularly important for a theory involving non-Abelian tensor fields, as a system of a $2$-form $C_{MNa}$ minimally coupled to the Yang-Mills field with an action
\be\label{CYM}
S_{CYM} = -\frac{1}{6}\int d^4 x F_{MNPa}F^{MNP}_a - \frac{1}{4}\int d^4 x \cF_{ABa}\cF^{AB}_a, \;\; F_{MNPa} = 3\nabla_{[M}C_{NP]a}
\ee
is not consistent: the divergence of the resulting equation of motion for $C_{MNa}$
\be\label{CYM2}
\frac{\delta S_{CYM}}{\delta C_{MNa}} = \nabla_P F^{MNP} =0, \;\; \nabla_N \frac{\delta S_{CYM}}{\delta C_{MNa}} =  \nabla_N \nabla_P F^{MNP a} = -\frac{1}{2}f_{abc}\cF_{NP b}F^{MNP}_c=0
\ee
is an unacceptably strong constraint on the fields, not encountered in the Abelian model, where $\partial_N \partial_P F^{MNP}\equiv 0$. A solution to this problem was proposed in \cite{nishino}, where a St\"uckelberg field and, effectively, a mass term for the tensor field were added. The bosonic model, obtained by Scherk and Schwarz by dimensional reduction, is also free from this problem due to the mass terms, as was shown in \cite{nishino2}. It is thus natural to ask whether this property holds for a supersymmetric model, and, in particular, for the action \p{actiontot} and equations of motion for the linear and vector multiplets. Indeed, their free equations of motion
\bea\label{linveceoms}
&\bD^2 D_\alpha \big( D{}^\beta \chi_\beta + \bD_{\dbeta}\bchi{}^\dbeta \big)=0,& \nn \\
&D^2 \bD_\dalpha \big( D{}^\beta \chi_\beta + \bD_{\dbeta}\bchi{}^\dbeta \big)=0,& \\
&D^\alpha \bD^2 D_{\alpha}S + \bD_\dalpha D{}^2 \bD^\dalpha S =0& \nn
\eea
satisfy identities
\bea\label{linveceomids}
&D^\alpha \bD^2 D_\alpha  \big( D{}^\beta \chi_\beta + \bD_{\dbeta}\bchi{}^\dbeta \big) = \bD_\dalpha D^2  \bD^\dalpha \big( D{}^\beta \chi_\beta + \bD_{\dbeta}\bchi{}^\dbeta \big)&, \nn \\
&D{}^2 \big( D^\alpha \bD^2 D_{\alpha}S + \bD_\dalpha D{}^2 \bD^\dalpha S  \big)=0, \;\; \bD{}^2 \big( D^\alpha \bD^2 D_{\alpha}S + \bD_\dalpha D{}^2 \bD^\dalpha S  \big)=0.&
\eea
For a non-Abelian system, one should expect that expressions
\be\label{nonabconstr}
\cD_\alpha \frac{\delta S}{\delta \chi_{\alpha a}} - \cbD_\dalpha \frac{\delta S}{\delta \bchi_{\dalpha a}} , \;\; \cD^2 \frac{\delta S}{\delta S_{ab}} ,\;\;\cbD^2 \frac{\delta S}{\delta S_{ab}}
\ee
should be proportional to a sum of other equations of motion.

Variations of \p{actiontot} with respect to the tensor, vector and scalar fields read
\bea
\frac{\delta S_{tot}}{\delta U} &=& \beta_3 \big( D^2 \bL + \bD^2 L \big), \label{eomU} \\
\frac{\delta S_{tot}}{\delta \chi_{\alpha a}} &=&  -2\beta_2 \cbD^2 \cD^\alpha L_a +3\im \beta_3 \kappa^{-1}\cbD^2 \big( \cW^\alpha_a L  \big) +2 \im \beta_1 \kappa f_{abc}\Psi{}^\alpha_{bc}, \label{eomchi} \\
\frac{\delta S_{tot}}{\delta \bchi_{\dalpha a}} &=&  2\beta_2 \cD^2 \cbD^\dalpha L_a +3\im \beta_3 \kappa^{-1}\cbD^2 \big( \cbW^\dalpha_a L  \big) +2 \im \beta_1 \kappa f_{abc}\bPsi{}^\dalpha_{bc}, \label{eombchi} \\
\frac{\delta S_{tot}}{\delta S_{ab}} &=& 2\beta_1 \big( \cD^\alpha \Psi_{\alpha ab} + \cbD_\dalpha \bPsi^\dalpha_{ab}  \big)+6\beta_0\kappa f_{[a|mn}\Phi_{mn|b]} \nn \\
&&-16\beta_2\kappa^{-1} \big( \cD^\alpha \cW_{\alpha [b}L_{a]} -\cW_{\alpha [b}\cD^\alpha L_{a]} - \cbW^\dalpha_{[b}\cbD_\dalpha L_{a]}  \big), \label{eomS} \\
\frac{\delta S_{tot}}{\delta X_{abc}} &=& 2\beta_0 \cbD^2 \Phi_{abc} +16\im \beta_1 \kappa^{-1} \cW_{\alpha[a}\Psi{}^{\alpha}_{bc]} -12\im \beta_{mass} \kappa f_{[a|mn}L_{mn|bc]}, \label{eomX} \\
\frac{\delta S_{tot}}{\delta \bX_{abc}} &=& 2\beta_0 \cD^2 \Phi_{abc} -16\im \beta_1 \kappa^{-1} \cbW^{\dalpha}_{[a}\bPsi_{\dalpha bc]} +12\im {\bar\beta}_{mass} \kappa f_{[a|mn}\bL_{mn|bc]}. \label{eombX}
\eea
It can then be shown by direct calculation using the algebra of derivatives \p{deralg} that
\bea\label{eomcons}
&&\cD_\alpha \frac{\delta S_{tot}}{\delta \chi_{\alpha a}}  - \cbD_{\dalpha}\frac{\delta S_{tot}}{\delta \bchi_{\dalpha a}} = 3\im\kappa^{-1} \Big( \cW_{\alpha a}\cD^\alpha \frac{\delta S_{tot}}{\delta U} +\cbW^{\dalpha}_a \cbD_\dalpha \frac{\delta S_{tot}}{\delta U}- \cbD_\dalpha \cbW^\dalpha_a \frac{\delta S_{tot}}{\delta U}   \Big) - \im \kappa f_{abc} \frac{\delta S_{tot}}{\delta S_{bc}}, \nn \\
&&\cD^2 \frac{\delta S_{tot}}{\delta S_{ab}} = 3\kappa f_{[a|mn} \frac{\delta S_{tot}}{\delta X_{mn|b]}} +8\kappa^{-1} \cbW_{\dalpha [a} \frac{\delta S_{tot}}{\delta \bchi_{\dalpha b]}}.
\eea
Therefore, the action \p{actiontot} describes a consistent system.

\section{Conclusion}
In this paper, the construction of the supersymmetric generalization
of the Scherk-Schwarz non-Abelian tensor model was discussed. It was
found that to consistently describe this system in terms of
superfields, the Yang-Mills field should be introduced via complex superpotentials
$\Omega$, $\bOmega$ parameterizing the complexified Yang-Mills supergroup, as was suggested by E.A. Ivanov
\cite{ivanovSYM,ivanovSYM2}. These potentials realize the full gauge symmetry
group of the ${\cal N}=1$, $d=4$ Yang-Mills theory, which includes
chiral and antichiral transformations parameterized by $\tilde\lambda$, $\tilde{\bar\lambda}$, as well as transformations parameterized by $k$. The chiral/antichiral transformations must be included in the algebra, which involves
chiral parameters, to make its closure possible. By gauge fixing
one can exclude $k$ but not $\tilde\lambda$, $\tilde{\bar\lambda}$
transformations from the algebra. The transformations of
the superfield tensor hierarchy involving $3$-, $2$-, $1$-forms and
scalars are otherwise similar to those of the bosonic model and to those proposed in \cite{becker2}. It was proved that the superfield
transformations, similarly to the bosonic ones, are reducible, as
they become trivial for a certain set of parameters. The simplest
possible superfield action whose Lagrangian involves only squares
of superfield strengths and is manifestly invariant was
constructed. It was shown that the superfield equations of motion it
produces do not lead to contradictions, which is a property of the
Scherk-Schwarz model but is non-trivial for models involving
non-Abelian tensor fields. The action for individual components
depends solely on gauge tensors and scalars via field-strength
tensors familiar from the bosonic theory and turns out to be extremely
non-trivial due to the presence of additional scalar fields, whose
existence is necessitated by supersymmetry.

The constructed model is an example of an interacting supersymmetric
theory with reducible non-trivially commuting gauge transformations,
and thus it would be of interest to consider its quantum version, in spite of its obvious non-renormalizability, as this is a challenge
for quantization methods \cite{BFV1,BFV2,BV,HT}. Another possible
direction of future research is the construction of the ${\cal N}=2$
superfield tensor hierarchy using the harmonic superfield approach
\cite{GIOS} and the corresponding generalization of the
Scherk-Schwarz model, as ${\cal N}=2$, $d=4$ multiplets involving
$2$ and $3$-forms are already known in various approaches
\cite{brandt1,hasler1,HOW,DKT,BHO,DK,IS}.

\section*{Acknowledgements}
Authors are grateful to E.A. Ivanov and S.M. Kuzenko for correspondence.

\section*{Appendix: The complete action}
The component action with all the fermions taken into account turns out to be rather complicated. We, therefore, prefer not to eliminate the auxiliary fields by their equations of motion and present the result of the integration over the anticommuting variables in each of the integrals \p{action3}-\p{actionW} separately. To calculate the actions, one sometimes needs to apply the derivatives to the explicit expressions for the field strengths \p{fieldstr}, such as in the case of $\cD_{(\alpha}\Psi_{\beta)ab}|$ and $\big[ \cD_\alpha, \cbD_\dalpha  \big]L_a |$. However, in many cases the use of the Bianchi identities \p{BIids} is very helpful. The integration over anticommuting variables is defined as
\bea\label{intdef}
\int d^4 x d^2 \theta F &=& \int d^4 x D^2 F|= \int d^4 x \cD^2 F|, \nn \\
\int d^4 x d^2 \bar\theta F &=& \int d^4 x \bD^2 F|= \int d^4 x \cbD^2 F|,  \\
\int d^4 x d^4 \theta F &=& \frac{1}{2}\int d^4 x \big(  D^2 \bD^2 + \bD^2 D^2 \big) F|= \frac{1}{2}\int d^4 x \big(  \cD^2 \cbD^2 + \cbD^2 \cD^2 \big) F|. \nn
\eea

The part of the action involving the $3$-form \p{action3} is
\bea\label{action3comp}
S_3 &=& \beta_3 \int d^4 x \Big\{ 8 \partial_{\alpha\dalpha} L \partial{}^{\dalpha \alpha}\bL -4\im D_\alpha \bL \partial{}^{\dalpha \alpha} \bD_\dalpha L - 4\im \bD_\dalpha L \partial{}^{\dalpha \alpha}  D_\alpha \bL + \nn \\
&&+ \frac{1}{4} \big(D^2 \bL+ \bD^2 L\big)^2 -\frac{1}{4} \big(D^2 \bL- \bD^2 L\big)^2    \Big\}| =\nn \\
&=&\beta_3 \int d^4 x \Big\{ -16 \partial_{A} L \partial{}^{A}\bL -4\im \big( \tilde{\sigma}{}^A \big)^{\dalpha\alpha} \big( \psi_\alpha \partial_A \bpsi_\dalpha + \bpsi_\dalpha \partial_A \psi_\alpha \big) + \frac{1}{4} K^2 + \nn \\
&&+ \big( \epsilon^{ABCD} H_{ABCD} -3 \kappa^{-1} K_a L_a + 3\kappa^{-1} \big( \cW_{\alpha a}\psi^\alpha_a +\cbW{}^{\dalpha}_a \bpsi_{\dalpha a}  \big)\big)^2    \Big\}.
\eea

The action containing the kinetic term of the $2$-form \p{action2} after applying four spinor derivatives to the integrand reads
\bea\label{action2comp}
S_2 &=& -\beta_2 \int d^4 x \Big\{ -4\cD_{\alpha\dalpha}L_a \cD^{\dalpha\alpha}L_a + \big[ \cD_{\alpha},\cbD_{\dalpha}  \big]L_a  \big[ \cD^{\alpha},\cbD^{\dalpha}  \big]L_a + L_a \big( \cD^2\cbD^2 +\cbD^2 \cD^2  \big)L_a + \nn \\
&& +2\cD^2L_a \cbD^2 L_a +4 \cD^\alpha \cbD^2 L_a \, \cD_\alpha L_a +4 \cbD_\dalpha \cD^2 L_a \, \cbD^\dalpha L_a +8\im \cD^\alpha L_a \, \cD_{\alpha\dalpha}\cbD^\dalpha L_a + 8\im \cbD^\dalpha L_a \, \cD_{\alpha\dalpha} \cD^\alpha L_a+\nn \\
 &&+ 16\im f_{abc}\cW_{\alpha b}L_c \cD^\alpha L_a + 16\im f_{abc}\cbW_{\dalpha b}L_c \cbD^\dalpha L_a   \Big\}|,
\eea
or, in components,
\bea\label{action2comp2}
S_2 &=& -\beta_2 \int d^4 x \Big\{8\nabla_{A}L_a \nabla^{A}L_a +\frac{256}{3}H_{ABC a}H^{ABC}_a+8\kappa^{-1}K_b K_{ab}L_a- 64\kappa^{-1} \cF^{AB}_b H_{ABab}L_a+ \nn \\
&&+ \frac{16}{3}\big( \sigma_D  \big)_{\alpha\dalpha}\epsilon^{ABCD}H_{ABCa} \big[ 8\kappa^{-1} \big( \cW^\alpha_m \bpsi^\dalpha_{am} - \cbW^\dalpha_m \psi^\alpha_{am} \big)  +64\im \kappa^{-2} \cW^\alpha_m \cbW^\dalpha_n \Phi_{amn}  \big] + \nn \\
&&+\big[ 8\kappa^{-1} \big( \cW_{\alpha b} \bpsi_{\dalpha ab} - \cbW_{\dalpha b} \psi_{\alpha ab} \big)  +64\im \kappa^{-2} \cW_{\alpha b} \cbW_{\dalpha c} \Phi_{abc}  \big]\big[ 8\kappa^{-1} \big( \cW^\alpha_m \bpsi^\dalpha_{am} - \cbW^\dalpha_m \psi^\alpha_{am} \big)  +64\im \kappa^{-2} \cW^\alpha_m \cbW^\dalpha_n \Phi_{amn}  \big]-\nn \\
&& -128 \kappa^{-2}L_a \cF_{ABb}\big( \big( \sigma^{AB} \big)_{\alpha\beta} \cW^\alpha_c \psi^\beta_{abc} +  \big( {\tilde\sigma}^{AB} \big)_{\dalpha\dbeta}\cbW^\dalpha_c \bpsi^\dbeta_{abc}   \big)+ \nn\\
&&  +32\im \kappa^{-1}L_a \big( \sigma^A \big)_{\alpha\dalpha} \big( \nabla_A \cW^\alpha_b \bpsi^\dalpha_{ab} + \nabla_A \cbW^\dalpha_b \psi^\alpha_{ab} -  \cW^\alpha_b \nabla_A\bpsi^\dalpha_{ab} - \cbW^\dalpha_b \nabla_A\psi^\alpha_{ab} \big)
-\nn \\
&& -24 \im f_{abc}L_a \big( \cW_{\alpha b}\psi^\alpha_c + \cbW_{\dalpha b}\bpsi^{\dalpha}_c  \big)-64\im \kappa^{-2} L_a K_c \big( \cW_{\alpha b}\psi^\alpha_{abc} + \cbW_{\dalpha b}\bpsi^{\dalpha}_{abc}  \big) - \nn \\
&&-128\kappa^{-2}L_a \cF_{ABc}\big( \big( \sigma^{AB} \big)_{\alpha\beta} \cW^\alpha_b \psi^\beta_{abc} +  \big( {\tilde\sigma}^{AB} \big)_{\dalpha\dbeta}\cbW^\dalpha_b \bpsi^\dbeta_{abc}   \big)+\nn \\
&& + 256\kappa^{-2} \big( \sigma^A   \big)_{\alpha\dalpha}L_a \Phi_{abc} \big( \cW^\alpha_b \nabla_A \cbW^\dalpha_c - \cbW^\dalpha_b \nabla_A \cW^\alpha_c \big)+ \nn \\
&& +128 \kappa^{-2} \cW^\alpha_b \cbW^\dalpha_c \psi_{\alpha ab}\bpsi_{\dalpha ac}  +8\im \big( \sigma^A  \big)_{\alpha\dalpha} \big( \psi^\alpha_a \nabla_A \bpsi^{\dalpha}_a + \bpsi^{\dalpha}_a \nabla_A  \psi^\alpha_a \big)+ \nn \\
&& -32\im \kappa^{-1} \cF_{ABb} \big( \big(\sigma{}^{AB}\big){}^{\alpha\beta} \psi_{\alpha a}\psi_{\beta ab} - \big({\tilde\sigma}{}^{AB}\big){}^{\dalpha\dbeta} \bpsi_{\dalpha a}\bpsi_{\dbeta ab} \big) + \nn \\
&&+64\im \kappa^{-1} H_{ABab} \big( \big(\sigma{}^{AB}\big){}^{\alpha\beta} \cW_{\beta b} \psi_{\alpha a}- \big({\tilde\sigma}{}^{AB}\big){}^{\dalpha\dbeta} \cbW_{\dbeta b}\bpsi_{\dalpha a}  \big) - \nn \\
&& - 128 \kappa^{-2} \cF_{ABc}\Phi_{abc} \big( \big(\sigma{}^{AB}\big){}^{\alpha\beta} \cW_{\beta b} \psi_{\alpha a}+ \big({\tilde\sigma}{}^{AB}\big){}^{\dalpha\dbeta} \cbW_{\dbeta b}\bpsi_{\dalpha a}  \big) + 8\kappa^{-1} K_{ab} \big(  \cW^\alpha_b \psi_{\alpha a} + \cbW_{\dalpha b}\bpsi^{\dalpha}_{ a}  \big)+ \nn \\
&& +16 \kappa^{-1}K_a \big[ \psi_{\alpha b}\psi{}^\alpha_{ab}  + \bpsi^\dalpha_b \bpsi_{\dalpha ab} -4 \im \kappa^{-1} \Phi_{abc} \big( \cW^\alpha_b \psi_{\alpha c} - \cbW_{\dalpha b}\bpsi^{\dalpha}_{ c} \big)  \big] + \nn \\
&& +64\im \kappa^{-2} \cW^\alpha_b \cbW^\dalpha_c \big( \psi_{\alpha a}\bpsi_{\dalpha abc} - \bpsi_{\dalpha a}\psi_{\alpha abc} \big) + 64\im \kappa^{-2} \cW^\alpha_b \cW^\beta_c \psi_{\alpha a}\psi_{\beta abc} -  64\im \kappa^{-2} \cbW^\dalpha_b \cbW^\dbeta_c \bpsi_{\dalpha a}\bpsi_{\dbeta abc} \Big\}.
\eea
The vector part of the action after performing the integration over $\theta$ variables reads
\bea\label{action1comp}
S_1 &=& -\beta_1 \int d^4 x \Big\{ -2 \cD_{(\alpha}\Psi_{\beta)ab}\cD^{(\alpha}\Psi^{\beta)}_{ab}  -2 \cbD_{(\dalpha}\bPsi_{\dbeta)ab}\cbD^{(\dalpha}\bPsi^{\dbeta)}_{ab} - \frac{1}{2} \big( \cD^\alpha \Psi_{\alpha ab} + \cbD_\dalpha \bPsi^\dalpha_{ab}  \big)^2 - \nn \\
&& -\frac{1}{2} \big( \cD^\alpha \Psi_{\alpha ab} - \cbD_\dalpha \bPsi^\dalpha_{ab}  \big)^2 +2 \cbD^2 \bPsi_{\dalpha ab} \bPsi^{\dalpha}_{ab} + 2 \cD^2 \Psi{}^\alpha_{ab}\Psi_{\alpha ab}\Big\}| = \nn \\
&=& -\beta_1 \int d^4 x \Big\{16 H_{ABab}H{}^{AB}_{ab} -64\kappa^{-2}\cF_{ABc}\cF^{AB}_d \Phi_{abc}\Phi_{abd} +32 \kappa^{-1}\epsilon^{ABCD}H_{ABab}\Phi_{abc}\cF_{CDc} - \frac{1}{2} K_{ab}^2 + \nn \\
&& +\frac{1}{2} \big(  \kappa f_{abc}L_{c} -8 \kappa^{-1} \cW_{\alpha c}\psi^\alpha_{abc} -8 \kappa^{-1} \cbW^{\dalpha}_c \bpsi_{\dalpha abc} +8\kappa^{-1} K_{c}\Phi_{abc}  \big)^2 + 8\im \big(  \sigma^A \big)_{\alpha\dalpha} \big( \bpsi^\dalpha_{ab}\nabla_A \psi^\alpha_{ab} + \psi^\alpha_{ab} \nabla_A   \bpsi^\dalpha_{ab} \big) + \nn \\
&& +64 \kappa^{-1} H_{ABab} \big[ \big( \sigma{}^{AB} \big)_{\alpha\beta} \cW^\alpha_d \psi^\beta_{abd}  +\big( {\tilde\sigma}{}^{AB} \big)_{\dalpha\dbeta} \cbW^{\dalpha}_d \bpsi^\dbeta_{abd}\big] +128 \kappa^{-2} \cW_{(\alpha c}\psi_{\beta)abc}\cW^{(\alpha}_d \psi^{\beta)}_{abd}+\nn \\
&&+128 \im \kappa^{-2}\cF_{ABc}\Phi_{abc} \big[ \big( \sigma{}^{AB} \big)_{\alpha\beta} \cW^\alpha_d \psi^\beta_{abd} -  \big( {\tilde\sigma}{}^{AB} \big)_{\dalpha\dbeta} \cbW^{\dalpha}_d \bpsi^\dbeta_{abd} \big] +128 \kappa^{-2} \cbW_{(\dalpha c}\bpsi_{\dbeta)abc}\cbW^{(\dalpha}_d \bpsi^{\dbeta)}_{abd}+\nn \\
&&+ \big(  \sigma^A \big)_{\alpha\dalpha} \big[  32 \kappa^{-1} \big( \cW^\alpha_c \bpsi^\dalpha_{ab} -\cbW^{\dalpha}_c \psi^\alpha_{ab} \big)\nabla_A \Phi_{abc} + 16 \im \kappa^{-1} \big( \cW^\alpha_c \bpsi^\dalpha_{ab} +\cbW^{\dalpha}_c \psi^\alpha_{ab} \big) H_{Aabc} \big] - \nn \\
&&-64 \kappa^{-1} \big(  \sigma^A \big)_{\alpha\dalpha} \big( \nabla_A\cW^\alpha_c \bpsi^\dalpha_{ab} - \nabla_A \cbW^{\dalpha}_c \psi^\alpha_{ab} \big)\Phi_{abc} +4\im \kappa f_{abc} \big( \psi_{\alpha c}\psi^\alpha_{ab} + \bpsi_{\dalpha c}\bpsi^\dalpha_{ab} \big) -\nn \\
&& -32\kappa^{-1}\cF_{ABc}\big[ \big( \sigma^{AB}  \big)_{\alpha\beta} \psi^\beta_{abc}\psi^\alpha_{ab}+ \big( {\tilde\sigma}{}^{AB}  \big)_{\dalpha\dbeta}   \bpsi^\dbeta_{abc}\bpsi^\dalpha_{ab} \big] +16\im \kappa^{-1} K_c \big[  \bpsi_{\dalpha abc}\bpsi^\dalpha_{ab}  +\psi_{\alpha abc}\psi^\alpha_{ab}\big] -\nn \\
&&- 16\im \kappa^{-1} \cbW_{\dalpha c}\bpsi^{\dalpha}_{ab}\bK_{abc}  - 16\im \kappa^{-1} \cW_{\alpha c}\psi^{\alpha}_{ab}K_{abc}\Big\}.
\eea
Integrating over anticommuting variables in \p{action0}, one finds
\bea\label{action0comp}
S_0 &=& \beta_0 \int d^4 x \Big\{ -4 \cD_{\alpha\dalpha}\Phi_{abc}\cD^{\dalpha\alpha}\Phi_{abc} + \big[ \cD_\alpha, \cbD_{\dalpha}  \big]\Phi_{abc}\big[ \cD^\alpha, \cbD^{\dalpha}  \big]\Phi_{abc} +2\cD^2\Phi_{abc}\cbD^2\Phi_{abc} +\nn \\
&&+\Phi_{abc}\big(\cD^2\cbD^2 +\cbD^2\cD^2   \big)\Phi_{abc} +2 \big( \cD^\alpha \cbD^2\Phi_{abc} + \cbD^2 \cD^\alpha \Phi_{abc} \big) \cD_\alpha\Phi_{abc} +2 \big( \cbD_\dalpha \cD^2\Phi_{abc} + \cD^2 \cbD_\dalpha \Phi_{abc} \big) \cbD^\dalpha\Phi_{abc}\Big\}| =\nn\\
&=&\beta_0 \int d^4 x \Big\{ -8 \nabla_A \Phi_{abc}\nabla{}^A\Phi_{abc} -2H_{Aabc}H{}^A_{abc} +2K_{abc}\bK_{abc}  +4\kappa^{-1} K_{d}H_{abcd}\Phi_{abc}-\\
&&-8\im\big(  \sigma^A \big)_{\alpha\dalpha} \big( \bpsi^\dalpha_{abc}\nabla_A \psi^\alpha_{abc} + \psi^\alpha_{abc}\nabla_A \bpsi^\dalpha_{abc}\big) -48\im f_{amn}\Phi_{nbc}\big( \cW_{\alpha m}\psi^\alpha_{abc} +  \cbW_{\dalpha m}\bpsi^\dalpha_{abc}  \big)- \nn \\
&& -12\kappa f_{abd}\psi_{\alpha dc}\psi^\alpha_{abc} + 12 \kappa f_{abd}\bpsi_{\dalpha dc}\bpsi^\dalpha_{abc} -16\im \kappa^{-2}\Phi_{abcd} \big(\cW_{\alpha dc}\psi^\alpha_{abc} + \cbW_{\dalpha dc}\bpsi^\dalpha_{abc}  \big)-\nn \\
&&-24\kappa^{-2}H_{abcd} \big(\cW_{\alpha dc}\psi^\alpha_{abc} - \cbW_{\dalpha dc}\bpsi^\dalpha_{abc}  \big)+ 24\im \cW_{\alpha d}f_{abm}\psi^\alpha_{mcd}\Phi_{abc} + 24\im \cbW_{\dalpha d}f_{abm}\bpsi^\dalpha_{mcd}\Phi_{abc} +\nn \\
&& +48\im \cW_{\alpha d}f_{adm}\psi^\alpha_{mbc}\Phi_{abc} + 48\im \cbW_{\dalpha d}f_{adm}\bpsi^\dalpha_{mbc}\Phi_{abc} \Big\}.\nn
\eea

The chiral integral \p{actionmass} responsible for scalar mass terms reads
\bea\label{actionmasscomp}
S_{mass} &=&  \int d^4 x \Big\{ 2 \im \beta_{mass}  \cD^2 L_{abcd} \, L_{abcd} +  2 \im \beta_{mass}  \cD^\alpha L_{abcd} \, \cD_\alpha L_{abcd}- \nn  \\&&-2 \im {\bar \beta}_{mass} \cbD^2 \bL_{abcd} \, \bL_{abcd} - 2 \im {\bar\beta}_{mass}  \cbD_\dalpha \bL_{abcd} \, \cbD^\dalpha \bL_{abcd}\Big\}| = \nn \\
&=&\int d^4 x \Big\{ -12 \im \beta_{mass} \kappa f_{abm}K_{mcd} \, L_{abcd} +12 \im {\bar \beta}_{mass} \kappa f_{abm}\bK_{mcd}\bL_{abcd}+ \nn \\&& +  72 \im \beta_{mass} \kappa^{2}  f_{[ab|m}\psi^\alpha_{m|cd]}  f_{[ab|n}\psi_{\alpha n|cd]}   - 72 \im {\bar\beta}_{mass} \kappa^{2}  f_{[ab|m}\bpsi_{\dalpha m|cd]} \, f_{[ab|n}\bpsi^\dalpha_{n|cd]} \Big\}.
\eea
Finally, the Yang-Mills component action is
\bea\label{actionWcomp}
S_W &=& -\beta_W \int d^4 x \Big\{ -2 \cD_{(\alpha}\cW_{\beta)a}\cD^{(\alpha} \cW^{\beta)}_a -2 \cbD_{(\dalpha}\cbW_{\dbeta)a}\cbD^{(\dalpha} \cbW^{\dbeta)}_a - \big(\cD^\gamma \cW_{\gamma a}   \big)^2 -\big(\cbD_\gamma \cbW^{\gamma} _{a}   \big)^2 +\nn \\
&&+ 8\im \big( \cW^\alpha_a \cD_{\alpha\dalpha}\cbW^\dalpha_a + \cbW^\dalpha_a \cD_{\alpha\dalpha} \cW^\alpha_a   \big) \Big\}| \nn \\
&=& -\beta_W \int d^4 x \Big\{ 4 \cF_{ABa}\cF^{AB}_a -2 K_a^2 + 8\im \big( \sigma^A \big)_{\alpha\dot\alpha}\big( \cW^\alpha_a \nabla_A \cbW^\dalpha_a + \cbW^\dalpha_a \nabla_A \cW^\alpha_a   \big) \Big\}.
\eea

\end{document}